# Formation and Evolution of Water-rich, Carbonaceous Planetesimals: Insights from Thermal models Based on Sample Analysis of (162173) Ryugu

Wataru Fujiya[1,*], Martin R. Lee[2], Bryan J. Travis[3], Takayuki Ushikubo[4,5], Satoshi Okuzumi[6], Kohei Fukuda[7,8], Shingo Sugawara[1], Akira Yamaguchi[9], Phillip A. Bland[10], Kentaro Terada[8]

[1]Faculty of Science, Ibaraki University, 2-1-1 Bunkyo, Mito, 310-8512 Ibaraki, Japan. [2]School of Geographical & Earth Sciences, University of Glasgow, Glasgow G12 8QQ, UK. [3]Planetary Science Institute, 1700 East Fort Lowell Road, Suite 106, Tucson, Arizona 85719, USA. [4]Kochi Institute of Core Sample Research, Japan Agency for Marine-Earth Science and Technology, 200 Monobe-Otsu, Nankoku, Kochi 783-8502, Japan. [5]Marine Core Research Institute, Kochi University, 200 Monobe-Otsu, Nankoku, Kochi 783-8502, Japan. [6]Department of Earth and Planetary Sciences, Institute of Science Tokyo, 2-12-1 Ookayama, Meguro, Tokyo 152-8551, Japan. [7]Forefront Research Center, The University of Osaka, 1-1 Machikaneyama-cho, Toyonaka, Osaka 560-0043, Japan. [8]Department of Earth and Space Science, The University of Osaka, 1-1 Machikaneyama-cho, Toyonaka, Osaka 560-0043, Japan. [9]National Institute of Polar Research, 10-3 Midoricho, Tachikawa, Tokyo 190-8518, Japan. [10]Department of Applied Geology, Curtin University of Technology, G.P.O. Box U1987, Perth, Western Australia 6845, Australia.

[*]Corresponding author: wataru.fujiya.sci@vc.ibaraki.ac.jp

*Short title: Evolution of the Ryugu parent planetesimal*

# Abstract

Planetesimal formation in protoplanetary disks is a fundamental process in the construction of planets. Nevertheless, how it proceeded is still poorly understood and intensely debated. Samples returned from asteroid (162173) Ryugu by the Hayabusa2 mission are rock fragments which are diverse but presumably from a single carbonaceous parent planetesimal. Thus, laboratory analyses of Ryugu samples provide an excellent opportunity to study the formation and evolution of water-rich planetesimals. Here we performed electron microscope observations, O-isotope measurements, and $^{53}Mn$-$^{53}Cr$ dating of carbonates in Ryugu particles that formed in the presence of liquid water. The O isotopic compositions of Ca- and Mg-carbonates (dolomites) suggest that they grew when the Ryugu parent planetesimal was cooling after being heated by radioactivity. The O isotopic equilibrium temperatures between dolomite and magnetite are estimated to be 15 (+11/−9) °C for Ryugu A0203 and >40 °C for Ryugu C0192. The $^{53}Mn$-$^{53}Cr$ ages of the A0203 and C0192 dolomites are 7.0 (+2.0/−3.2) and 2.6 (+0.7/−0.8) Myr after the birth of the solar system, respectively. Based on these constraints, we carried out a numerical simulation of the thermal evolution of Ryugu’s potential parent body where mud convection occurs. We found that the mud convection drastically changes the peak temperatures and the time to reach them. We concluded that our geochemical data can be explained if the Ryugu parent planetesimal with mud convection formed within 2 Myr after the birth of the solar system, and therefore, that mudball-like planetesimals occurred in the early solar system, likely in distal regions.

*Keywords: Ryugu, Planetesimal, Dolomite, Age, Convection*

# 1. Introduction

In the standard theory of planet formation, planets are created from planetesimals, which originate through the accumulation of tiny solid (dust) particles in protoplanetary disks (e.g., Johansen et al. 2014; Simon et al. 2024). In the solar system, remnants and fragments of planetesimals are preserved as small bodies like asteroids, from which most meteorites originate. Unlike dust and planets, planetesimals embedded in protoplanetary disks are not directly accessible through astronomical observations. Meteorite analyses therefore provide valuable insights into the formation and evolution of planetesimals.

Using the isotopic compositions of various elements such as O, Cr, and Ti, meteorites can be divided into two groups, namely, carbonaceous chondrites (CCs) and non-carbonaceous meteorites (NCs) (e.g., Warren 2011; Kleine et al. 2020). Recently, Hopp et al. (2022) and Spitzer et al. (2023) have shown that samples from asteroid 162173 Ryugu and CI chondrites have Fe and Ni isotopic compositions distinct from the meteorites other than CIs. This suggests that the solar nebula had at least three source regions of planetesimals, which formed the parent bodies of NCs, CCs (other than CIs and Ryugu), and CIs/Ryugu.

We now know that there are some differentiated meteorites that belong to the CC group. For example, Kruijer et al. (2017) reported CC-like Mo isotopic compositions of iron meteorites, some of which are derived from the Fe-Ni core of differentiated planetesimals. Given that the abundance of $^{26}Al$, a short-lived radionuclide with a half-life of ~0.7 Myr, was the main determinant of the thermal evolution of planetesimals, chondritic (i.e., unmelted) parent planetesimals must have accreted later than achondritic (i.e., melted) parent planetesimals in general (Sugiura & Fujiya 2014). Therefore, the fact that CCs and NCs include both chondrites and achondrites suggests prolonged planetesimal formation in their source regions. Inferred ages of meteorites suggest that the parent planetesimals represented by, e.g., IC iron and ordinary chondrite (OC) parent bodies started to form almost simultaneously with Ca- and Al-rich inclusions (CAIs; the oldest solids in the solar system) and lasted for ~2 Myr in the NC source region. Conversely, in the CC (other than CI and Ryugu parent bodies) source region, meteorite parent planetesimals represented by, e.g., IIC iron and CR chondrite parent bodies started to form at ~1 Myr after CAIs and lasted for ~2.5 Myr (Kleine et al. 2020 and references therein). Although the accretion time of the CI chondrite parent body is estimated to be from 3 to 4 Myr after CAIs based on the formation ages of carbonates (Fujiya et al. 2013), there are few reports providing accurate ages for Ryugu samples (Sugawara et al. 2024; Kawasaki et al. 2026). Therefore, the thermal evolution of Ryugu’s parent planetesimal is poorly understood, and further studies are clearly needed.

Samples returned from asteroid Ryugu are CI chondrite-like materials based on their petrology and chemical/isotopic compositions (e.g., Nakamura et al. 2022; Nakamura et al. 2023; Yamaguchi et al. 2023). Their chemical composition is akin to that of the Sun, indicating minimal volatility-controlled elemental fractionation in the solar nebula (Yokoyama et al. 2023a). They contain abundant volatile materials such as water (preserved in hydrous minerals) and organic matter (Ito et al. 2022; Yabuta et al. 2022; Naraoka et al. 2023). While the Ryugu samples are chemically primitive materials, they have undergone extensive aqueous alteration on the putative Ryugu parent body. Various secondary minerals, including phyllosilicates, carbonates, magnetite, and sulfide, formed in the presence of liquid water during aqueous alteration. The Ryugu samples show no evidence for thermal metamorphism, contrary to the remote sensing observation by near-infrared spectroscopy revealing a faint absorption feature around 2.7 μm attributed to OH-bearing minerals (Kitazato et al. 2019). Rather, the faint 2.7 μm absorption is attributed to space weathering of the Ryugu surface resulting in amorphization, partial melting, reduction from $Fe^{3+}$ to $Fe^{2+}$, and dehydration of surface material (Noguchi et al. 2022; Matsuoka et al. 2023).

Previous analyses of Ryugu samples revealed that millimeter size pieces commonly contain various clasts with distinct petrology (Nakamura et al. 2023; Yamaguchi et al. 2023). Moreover, volatile compositions such as N isotopic ratios and concentrations differ between individual Ryugu particles (Hashizume et al. 2024). Clearly, the Ryugu samples are a heterogeneous breccia and a mixture of a variety of smaller particles (clasts) which have undergone variable histories of aqueous alteration.

In this work, we aim to understand how the Ryugu parent planetesimal formed and its internal structure evolved during aqueous alteration. We obtained a comprehensive dataset of the age of aqueous alteration combined with the conditions such as temperatures under which the reactions took place in order to investigate the history of water-rock interaction. First, we estimated the age of aqueous alteration from the $^{53}Mn$-$^{53}Cr$ decay system of resulting carbonates, where a short-lived radionuclide $^{53}Mn$ decays to $^{53}Cr$ with a half-life of 3.7 Myr. Next, we evaluated the alteration temperatures using the O isotopic compositions of a pair of secondary minerals and utilizing their temperature dependent isotopic fractionation. We then interpret the geochemical and petrological data in a framework of the so-called mudball model (Bland & Travis 2017), where materials behaved as convective mud rather than a rigid, spatially fixed rock in planetesimals.

Our model indicates that the individual mud particles underwent aqueous alteration under varying physicochemical conditions during convection, and subsequently were brought together, implying that the samples from mudball asteroids are necessarily a mixture of a variety of particles or clasts. Ryugu samples serve as an excellent testbed for the mudball model, because individual samples are known to be heterogeneous but must be derived from the original, single parent body. Mud convection is not the only mechanism that brings diverse particles together, and for instance, brecciation resulting from impacts undoubtedly occurs as well. Nevertheless, if the constituent particles were small and lacked cohesion, mud convection would have inevitably occurred in water-rich planetesimals. Vigor of convection is characterized by the Rayleigh number (Ra). If Ra exceeds a critical value (~1000-8000, depending on temperature and boundary stress conditions), convection can occur. In our study, Ra is approximately $1.2 \times 10^6$, well in excess of critical values.

This paper is structured as follows. In Section 2, we describe the methods for sample characterization and isotope measurements, and the framework of the mudball model. In Section 3, we provide the mineralogy and petrology of our Ryugu samples, the O- and Mn-Cr-isotope data, and the results of our simulation. In Section 4, we first discuss the formation conditions of aqueous alteration and the ages of carbonates. Then, we try to unify the information from individual particles to construct a model of the Ryugu parent body. Finally, we discuss the formation and evolution of the Ryugu parent body in the context of current planetesimal formation theories. We summarize this work in Section 5.

# 2. Materials and methods

## 2.1. Samples

We analyzed three Ryugu particles, A0203, C0022, and C0192, allocated at the first Announcement of Opportunity (AO) for Ryugu samples by Japan Aerospace Exploration Agency (JAXA). These particles were embedded in epoxy and polished without using water. The surface of the polished sections was coated with carbon to prevent charging of their surface during electron microscope observation and ion microprobe analysis.

We observed the polished sections and searched for dolomite grains based on the X-ray maps of the sections using the field-emission scanning electron microscope (FE-SEM: JEOL JSM-7100F) with the energy dispersive X-ray spectrometer (EDS: Oxford Instruments X-Max 70) at National Institute of Polar Research, Japan (NIPR). The electron beam intensity was limited to 1 nA to avoid beam damage.

## 2.2. Transmission electron microscopy

Electron-transparent wafers for transmission electron microscopy (TEM) work were cut and extracted from carbonate grains in Ryugu C0022 (three wafers), C0192 (three wafers), and A0203 (two wafers) using a Helios xenon plasma Focused Ion Beam (PFIB) at the University of Glasgow (UoG). The wafers are typically 10 μm in length by 6 μm in depth and 0.1 μm in thickness. The FIB was operated at 30 kV and using various beam currents during the milling process. The wafers were lifted out using an *in-situ* micromanipulator then welded to a copper support grid using electron- and ion-deposited platinum. TEM work employed a FEI T20 TEM at the UoG. The copper grids with wafers attached were loaded into a double-tilt goniometer holder, then bright-field images and selected area electron diffraction (SAED) patterns were acquired at 200 kV.

## 2.3. Oxygen-isotope measurement

The *in-situ* O-isotope analyses on five and seven dolomite grains from Ryugu A0203 and C0192, respectively, were performed using secondary ion mass spectrometry (SIMS): the CAMECA IMS 1280-HR ion microprobe at Kochi Institute for Core Sample Research, Japan Agency for Marine-Earth Science and Technology (JAMSTEC). Negative ions of $^{16}O^-$, $^{17}O^-$, and $^{18}O^-$, produced by a focused $Cs^+$ primary ion beam (~20 pA, 3-4 μm in diameter), were simultaneously detected with a Faraday cup (FC) for $^{16}O^-$ signals and two electron multipliers (EMs) for $^{17}O^-$ and $^{18}O^-$. The impact energy of the primary ion beam was 20 keV. Other analytical conditions were similar to those by Ushikubo & Kimura (2021). The measurement time was approximately 10 minutes including pre-sputtering.

Instrumental mass fractionation (IMF), which depends on the Fe contents (#Fe defined as a molar ratio of Fe/(Fe+Mg)) of dolomite, was corrected using a series of dolomite–ankerite standards (Śliwiński et al. 2016; Kita et al. 2024). The Fe# of the analyzed dolomites was measured using the SEM-EDS (JEOL JSM-IT200 with Oxford Instruments X-max 50) at Ibaraki University. The UWC 3 calcite (Kozdon et al. 2009) was used as a running standard. Kita et al. (2024) noted that IMF could also depend on the Mn contents of dolomite. Thus, we also calculated the O isotopic compositions of Ryugu dolomites that were corrected for IMF by using #(Fe+Mn): a molar ratio of (Fe+Mn)/(Fe+Mn+Mg) of the dolomite–ankerite standards (Table **3**).

The $^{16}O^-$ count rate of UWC 3 was typically $\sim 2.0 \times 10^7$ cps. The obtained $^{17}O/^{16}O$ and $^{18}O/^{16}O$ ratios are expressed as the delta notation, which represents the permil deviations from the isotope ratios of the Standard Mean Ocean Water (SMOW), defined as $\delta^{i}O = (R_{sample}/R_{SMOW} - 1) \times 1,000$ where i is 17 or 18, $R$ is either $^{17}O/^{16}O$ or $^{18}O/^{16}O$, and $R_{sample}$ and $R_{SMOW}$ are the isotope ratios of the unknown and SMOW, respectively. We also define the $\Delta^{17}O$ value, which represents the deviation from the terrestrial fractionation line in a conventional O-three-isotope plot with a slope of 0.52 following the mass-dependent isotopic fractionation law, defined as $\Delta^{17}O = \delta^{17}O - 0.52 \times \delta^{18}O$. The uncertainties on $\delta^{17}O$, $\delta^{18}O$, and $\Delta^{17}O$ values were typically ±1.15, ±0.98, and ±1.35‰ ($2\sigma$), respectively.

Then, *in-situ* O-isotope analyses on ten and eleven magnetite grains from Ryugu A0203 and C0192, respectively, were undertaken using the same ion microprobe at JAMSTEC as used for the dolomite analysis. Negative ions of $^{16}O^-$, $^{17}O^-$, and $^{18}O^-$, produced by a focused $Cs^+$ primary ion beam (~40 pA, 3-4 µm in diameter), were simultaneously detected with a FC for $^{16}O^-$ signals and two EMs for $^{17}O^-$ and $^{18}O^-$. The measurement time was approximately 10 minutes including pre-sputtering. In contrast to the dolomite analysis, we reduced the impact energy of $Cs^+$ primary ion beam from 20 to 13 keV, which can suppress instrumental mass bias due to a crystal orientation effect (Huberty et al. 2010). We used a magnetite standard consisting of a number of grains with random crystal orientation to evaluate the reproducibility. The $^{16}O^-$ count rate of the standard was typically $\sim 4.0 \times 10^7$ cps. The uncertainties, which include variations caused by the crystal orientation effect, on $\delta^{17}O$, $\delta^{18}O$, and $\Delta^{17}O$ values were typically ±1.14, ±0.94, and ±1.35‰ ($2\sigma$), respectively.

After the SIMS analyses, pits produced by the primary ion beam were examined using the FE-SEM at NIPR or at Ibaraki University (Hitachi High-Tech S-4800). Then, data were omitted if the primary ion beam did not properly hit the grains.

## 2.4. $^{53}Mn$-$^{53}Cr$ dating

Next, we carried out Mn-Cr isotope analysis using the NanoSIMS 50 at Max Planck Institute for Chemistry in Mainz. We analyzed four and five dolomite grains in Ryugu A0203 and C0192, respectively. Two of the five grains in Ryugu C0192 were analyzed twice at different locations. Since the dolomite grains in our samples are small or do not have large areas free of cracks and pores, which could introduce Cr contamination (see Section 3.1), we adopted an ion imaging technique for $^{53}Mn$-$^{53}Cr$ dating to exclude secondary ion signals from phases other than dolomite. An $O^-$ primary ion beam of ~100 pA in intensity and ~300 nm in size was generated by the Hyperion source and rastered over $3 \times 3$ $\mu m^2$ areas. We acquired a series of secondary ion images of $^{43}Ca^+$, $^{52}Cr^+$, $^{55}Mn^+$, $^{57}Fe^+$ (in magnetic field #1) and $^{53}Cr^+$ (in magnetic field #2) detected using four EMs in a combined multi-collection and peak-jumping mode. The total number of acquired ion images was 80 for each ion species, and the measurement time was ~980 and ~4900 seconds for magnetic fields #1 and #2, respectively. According to the secondary ion images, we integrated ion signals from regions of interest. We used the synthetic dolomite standards Dol#0, Dol#2 and Dol#6 (Sugawara et al. 2024), which contain sufficient amounts of Mn and Cr, and Fe contents of 0 mol% (below detection limit), 2 mol%, and 6 mol% (in total cations), respectively, to obtain the Mn/Cr relative sensitivity factor (RSF defined as $(^{55}Mn^+/^{52}Cr^+)_{SIMS}/(^{55}Mn/^{52}Cr)_{true}$).

We took special care to analyze the standards and the Ryugu samples under the same condition including the measurement time and raster size. Keeping analytical conditions the same is critical for accurate $^{53}Mn$-$^{53}Cr$ dating because the RSF values varied during measurements depending on the depth of the pits produced by the primary ion beam as observed by Sugawara et al. (2024) (see Section 3.3).

The IMF of $^{53}Cr/^{52}Cr$ ratios was corrected by assuming that the synthetic dolomite standards have the terrestrial $^{53}Cr/^{52}Cr$ ratio of 0.113459 (Papanastassiou 1986). The obtained $^{53}Cr/^{52}Cr$ ratios are expressed as the delta notation, which represents the permil deviations from the isotopic ratio of the terrestrial standard, defined as $\delta^{53}Cr = (R_{sample}/R_{standard} - 1) \times 1,000$ where $R_{sample}$ and $R_{standard}$ represent the $^{53}Cr/^{52}Cr$ ratios of the unknown and terrestrial standard, respectively. After the NanoSIMS analyses, the SIMS pits were examined using the FE-SEM at NIPR.

## 2.5. Numerical simulation of the thermal evolution of the Ryugu parent planetesimal

We performed a 2-D numerical simulation of a spherical model of Ryugu’s potential parent body. We assume a 50 km radius parent body that formed at 2 Myr after CAIs, composed of an unconsolidated mixture of rock grains and ice crystals. Analyses of Ryugu samples indicate a typical water to rock ratio (W/R) of ~0.6, with essentially all rock grains on the order of 50 μm or smaller (Nakamura et al. 2023). All particles are considered fines in this study, as justified below. Surface gravity is about 0.028 m $s^{-2}$; internal gravity varies with radius and density.

In this model, when liquid water is present, we assume that all rock grains are suspended within it; the resulting particle-laden liquid behaves like mud and flows through the interior of the planetesimal. We use 3.3 g $cm^{-3}$ for rock grain density and 2.6 g $cm^{-3}$ for serpentine; factoring in the $H_2O$ content, this gives an overall bulk density of 2.0 g $cm^{-3}$, typical of many asteroids and consistent with the observation of Ryugu (Watanabe et al. 2019). Other relevant rock properties include specific heat (840 J $kg^{-1}$ $K^{-1}$) and thermal conductivity (3.0 W $m^{-1}$ $K^{-1}$). The SUPCRT92 code by Johnson et al. (1992) provides $H_2O$ properties. Thermal conductivity of water and ice are temperature dependent; thermal properties of mud are based on volumetric fractions of particles and $H_2O$. Mud viscosity is a function of particle size, particle volume fraction, and water content.

In our model, surface temperature depends weakly on latitude. Model equatorial surface temperature is taken at −200 °C (73 K); poles are 10 °C colder, with a sinusoidal dependence from equator to poles. Initial internal temperature is set to 73 K. Radioactive decay and serpentinization drive the internal heating.

Radioisotopes used, at 2 Myr after CAIs, are: $^{26}Al$, $^{238}U$, $^{235}U$, $^{232}Th$, $^{40}K$, $^{60}Fe$ with abundances ($kg\ kg^{-1}$) of $7.29 \times 10^{-8}$, $2.64 \times 10^{-8}$, $0.86 \times 10^{-8}$, $5.21 \times 10^{-8}$, $66.0 \times 10^{-8}$, $5.86 \times 10^{-8}$, respectively. Radionuclides are assumed present in all mud particles. We include both short-lived and long-lived radionuclides. Long-lived radionuclides may cause a secondary increase in temperature after the initial heating by short-lived radionuclides, but this is expected only in sufficiently large planetesimals and after convection has ceased. Serpentinization is an exothermic reaction and consumes some of the $H_2O$ present. There are several candidate reactions, for example, forsterite, enstatite, and fayalite produce serpentine, brucite, and magnetite. Reaction rate is temperature dependent and follows an exponential form. Peak reaction rate occurs at about 240 °C, but will proceed at much lower temperatures, just more slowly. The reaction consumes roughly 30% of the $H_2O$ present in our case.

The governing equations of mass, momentum, and energy are solved numerically with a conservative time-stepping finite volume discretization in spherical coordinates (with longitudinal symmetry for our 2-D model) using a numerical grid of 50 zones radially and 64 zones in latitude. A random 1% perturbation is added to the W/R ratio and temperature when determining the initial conditions of each computational grid cell. The numerical simulation is implemented in the MAGHNUM computer program (e.g., Bland & Travis 2017; Travis et al. 2018).

## 3. Results

### 3.1. Mineralogy and petrology

Our Ryugu samples underwent extensive aqueous alteration and are largely composed of phyllosilicate matrix with magnetite, Fe sulfides, and carbonates. Minor minerals include ilmenite, Ca phosphates, etc. We found neither anhydrous silicates like olivine and pyroxene nor Ca carbonates, indicating that our Ryugu samples do not contain the “less-altered lithology” as reported by Nakamura et al. (2023). The dominant carbonate mineral in Ryugu A0203, C0022, and C0192 (Figure 1a) is dolomite, but we also found a few Fe-magnesite grains (or, often called breunnerite) as large as 50 μm in Ryugu C0022 (Figure 1b). These mineralogical and petrological features are typical for Ryugu samples characterized to date (Nakamura et al. 2023; Yamaguchi et al. 2023).

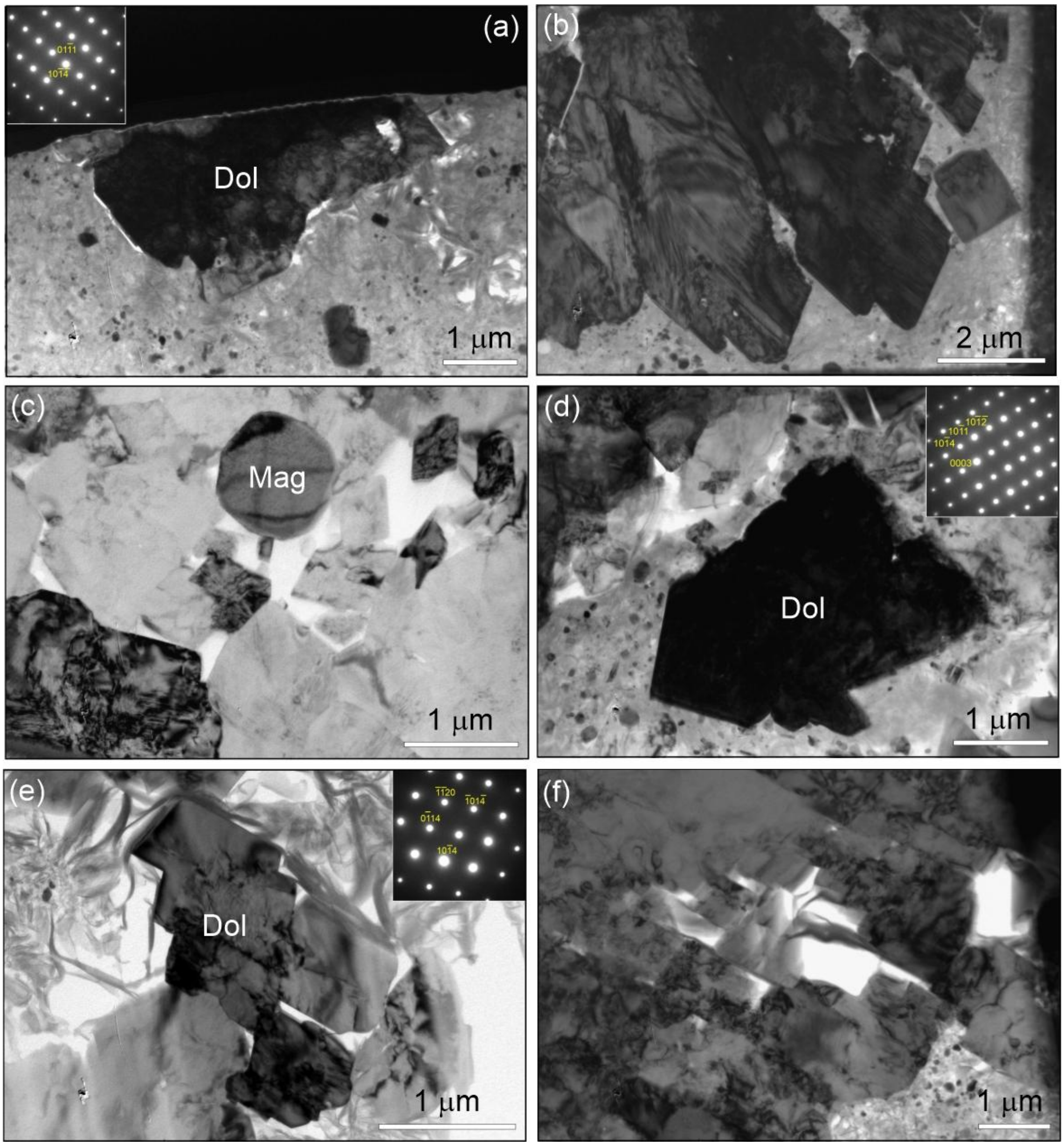

**Figure 1.** Bright-field TEM images of carbonate grains in three Ryugu particles. (a) A single dolomite (Dol) grain in Ryugu C0022, below and to the sides of which is fine-grained matrix. The inset is a SAED pattern of the dolomite grain, and the black band along the top of the image is FIB-deposited platinum. (b) An aggregate of relatively large euhedral breunnerite grains in Ryugu C0022. (c) A cluster of dolomite grains in Ryugu A0203. The individual grains range in size from a couple of μm (bottom left) to sub-μm (grains in the middle and upper right-hand side). Between the dolomite grains is pore space (white). The sub-circular grain of magnetite (Mag) is the only mineral apart for dolomite in this field of view. (d) A single euhedral dolomite grain in Ryugu A0203 that is enclosed by fine-grained matrix. The inset is a SAED pattern of the dolomite grain. (e) A euhedral dolomite grain in Ryugu C0192 with a corresponding SAED pattern inset. To the sides of the grain are pores (white) containing phyllosilicate crystals. (f) Part of a large dolomite grain in C0192 that contains subgrains that are recognizable by differences in diffraction contrast (i.e., greyscale). The rhomb-shape white areas are pores, and a small amount of fine-grained matrix occurs in the lower right.

Dolomite grains in Ryugu C0022 are less than 10 μm in size (Figure 1a), and so we did not measure their O isotopic compositions. The breunnerite in this sample forms large euhedral grains that comprise intergrowths of multiple crystals (Figure 1b). Ryugu A0203 lacks single large dolomite grains. Instead, we often encountered clusters of euhedral dolomite grains, many of which are a few μm to sub-μm in size (Figures 1c and 2a). To our knowledge, such dolomite clusters have not been reported in Ryugu samples to date. Ryugu A0203 also contains individual euhedral dolomite grains enclosed within the fine-grained matrix (Figure 1d). Ryugu C0192 has some small (few μm size) euhedral dolomite grains within a porous phyllosilicate matrix (Figure 1e), although the typical grain size of dolomite in this sample is a few tens of μm (Figure 1f). There are often cracks, pores, and/or inclusions within these relatively large grains (Figures 1f and 2b), making the ion microprobe analyses difficult. We thus used a ~3-4 μm $Cs^+$ primary ion beam for the O-isotope analysis and acquired secondary ion images using a ~300 nm $O^-$ primary ion beam for $^{53}Mn$-$^{53}Cr$ dating to analyze small crack- and pore-free areas in dolomites.

The magnetite grains in Ryugu A0203 analyzed have equant and/or euhedral shapes (Figure 2c) while those in Ryugu C0192 and C0022 are spherulitic, i.e., they have a radial fibrous structure (Figure 2d). Framboidal and plaquette magnetite was also identified in all samples. We found magnetite grains larger than ~10 μm in our Ryugu samples, for which we analyzed O-isotopes (but we did not analyze O-isotopes for the Ryugu C0022 magnetite).

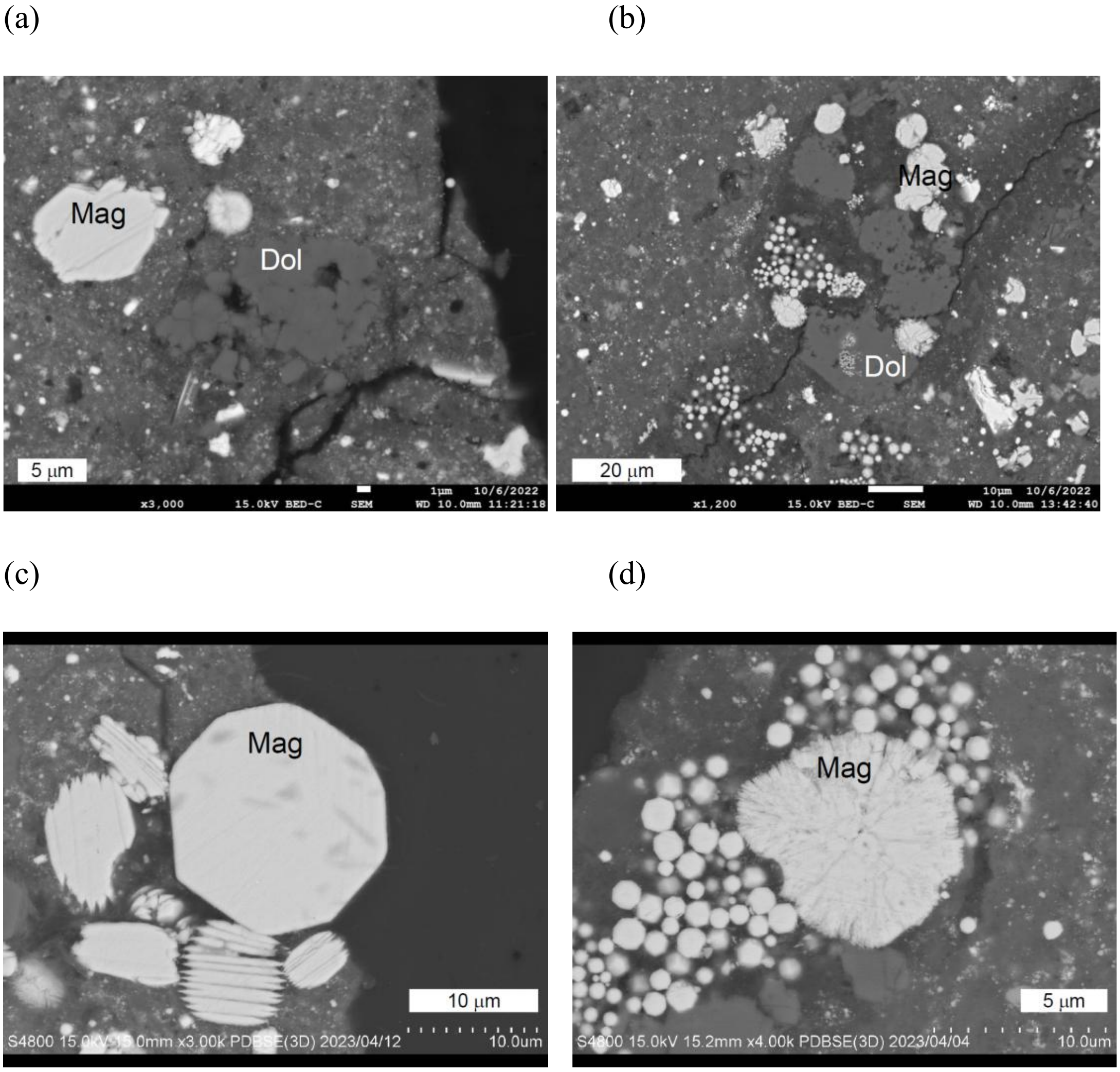

**Figure 2.** Back-scattered electron images of dolomite (Dol) and magnetite (Mag) grains in Ryugu particles. (a) Dolomite #4 in Ryugu A0203. Small grains of a few μm cluster. A euhedral grain of magnetite #3b is located nearby. (b) Dolomite #1 in Ryugu C0192. Small pores and inclusions can be seen within the grain. (c) Magnetite #3a in Ryugu A0203. Equant, euhedral grain with well-developed crystal facets. (d) Magnetite #1 in Ryugu C0192. Spherulitic grain with a radial fibrous structure.

## 3.2. Oxygen isotopic compositions of dolomite and magnetite

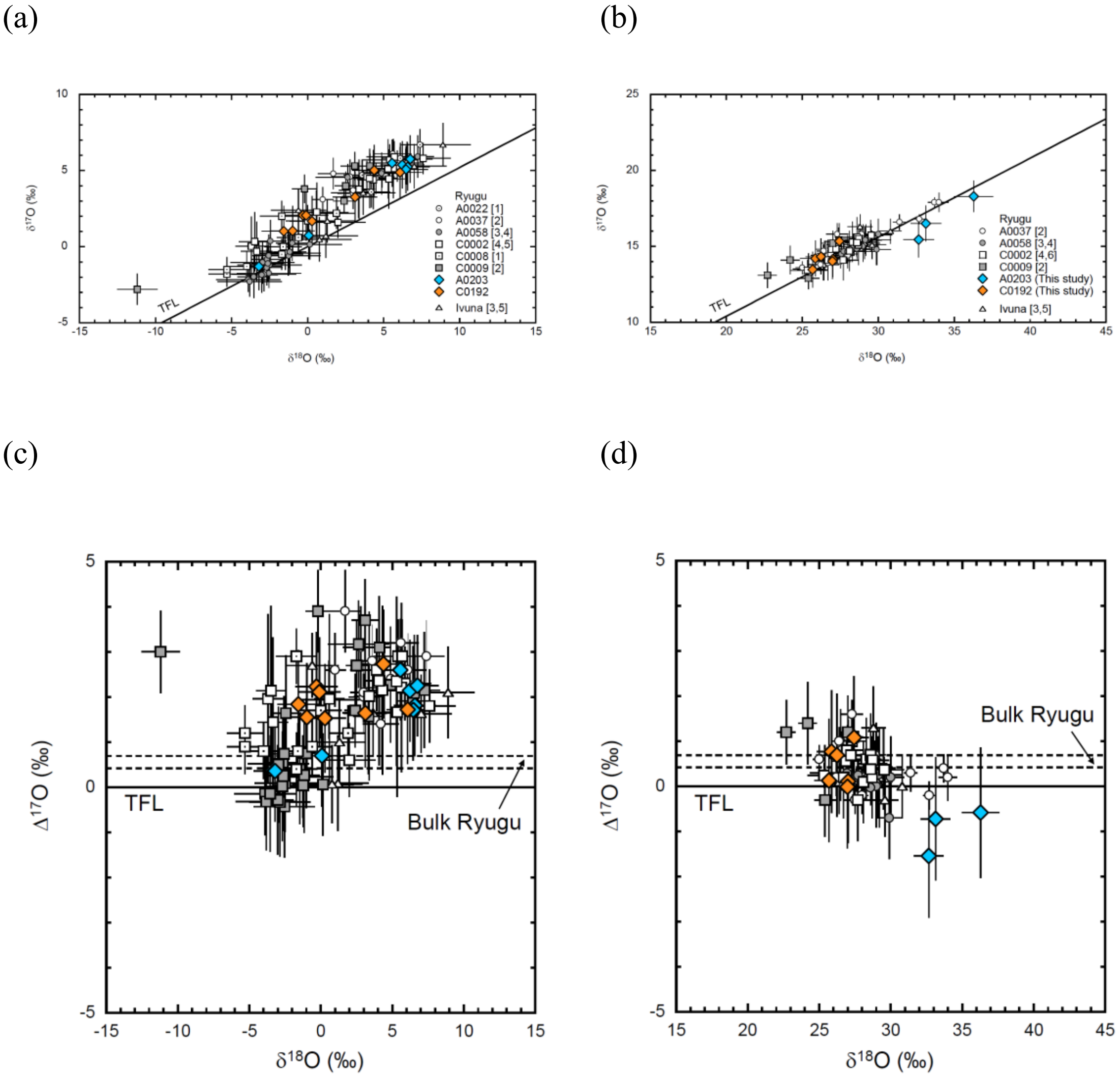

**Figure 3.** Oxygen isotopic compositions of magnetite and dolomite in Ryugu samples and the Ivuna CI chondrite. Conventional O-three-isotope plot showing $\delta^{18}O$ and $\delta^{17}O$ values of magnetite (a) and dolomite (b). $\delta^{18}O$ vs. $\Delta^{17}O$ diagram of magnetite (c) and dolomite (d). Data sources: [1] Nakamura et al. (2022) [2] McCain et al. (2023) [3] Yokoyama et al. (2023a) [4] Kita et al. (2024) [5] Kawasaki et al. (2026) [6] Fujiya et al. (2023). For reference, the terrestrial fractionation line (TFL) following mass-dependent isotopic fractionation (solid lines) and bulk $\Delta^{17}O$ values of Ryugu samples (Nakamura et al. 2022; Yokoyama et al. 2023a; Tang et al. 2023; Greenwood et al. 2023; the dotted lines show the highest and lowest values reported so far) are shown. Errors are $2\sigma$.

Of the ten and eleven magnetite grains from Ryugu A0203 and C0192, respectively, whose O isotopic compositions were measured, seven (A0203) and eight (C0192) grains were confirmed to have been properly hit by the primary ion beam according to SEM inspection. Thus, hereafter we only use data from these grains for discussion.

The O-isotope data of the magnetite analyzed are tabulated in Table 1 and shown in an O-three-isotope plot (Figure 3a) and a $\delta^{18}O$ vs. $\Delta^{17}O$ diagram (Figure 3c) together with the data previously reported for Ryugu samples and the Ivuna CI chondrite. The $\delta^{18}O$ and $\Delta^{17}O$ values range from −3.20 to 6.76‰ and 0.36 to 2.73‰, respectively. Our data are broadly consistent with previously reported values (Rowe et al. 1994; Nakamura et al. 2022; Yokoyama et al. 2023a; McCain et al. 2023; Kita et al. 2024; Kawasaki et al. 2026). Most of the analyzed magnetite grains in Ryugu A0203 are euhedral and equant. Their $\Delta^{17}O$ values vary from 0.36 to 2.60‰, and the O-isotope data make two clusters that have lower $\delta^{18}O$ and $\Delta^{17}O$ values, and vice versa. It seems that the two data points with lower $\delta^{18}O$ and $\Delta^{17}O$ values correspond to polyhedral grains (Figure 2c) while the other data are from grains with rounded shapes. Conversely, the analyzed magnetite grains in Ryugu C0192 are typically spherulitic, and their $\Delta^{17}O$ values (1.92 ± 0.29‰, $N = 8$; 2SE) show only a small variation and tend to be higher than those of the C0192 dolomites.

Similarly, we analyzed five and seven dolomite grains from Ryugu A0203 and C0192, respectively, for their O isotopic compositions, and we found that the primary ion beam properly hit three (A0203) and six (C0192) grains. Only data from these grains can be used for discussion.

The obtained O-isotope data of the dolomites are shown in Figures 3b and 3d together with the data reported by previous studies. The data are also tabulated in Table 1. The analyzed dolomite grains have only a small variation in $\delta^{18}O$ values as observed by previous studies (Piralla et al. 2020; Nakamura et al. 2022; Yokoyama et al. 2023a; McCain et al. 2023; Fujiya et al. 2023; Kita et al. 2024; Kawasaki et al. 2026). The $\delta^{18}O$ values of the A0203 and C0192 dolomites clustered at 34.03 ± 2.27‰ ($N = 3$; 2SE) and 26.54 ± 0.58‰ ($N = 6$; 2SE), respectively. Notably, the $\Delta^{17}O$ values of the A0203 and C0192 dolomites are systematically different (−0.95 ± 0.60‰ and 0.46 ± 0.36‰; 2SE).

As mentioned in Section 2.3, we also calculated the $\delta^{18}O$, $\delta^{17}O$, and $\Delta^{17}O$ values of the dolomites that were corrected for IMF based on #(Fe+Mn) of the dolomite-ankerite standards. Since most of the previous studies did not show O-isotope data corrected by taking Mn contents into account, our data cannot be compared with previous data but are instead tabulated in Table **3**. The $\delta^{18}O$ values of the A0203 and C0192 dolomites calculated as such are 30.70 ± 1.96‰ ($N$ = 3; 2SE) and 23.47 ± 0.61‰ ($N$ = 6; 2SE), respectively. We emphasize that the #Fe and #(Fe+Mn) are not systematically different between the A0203 and C0192 dolomites, i.e., their systematic O-isotope difference is not due to contrasting chemical compositions.

**Table 1**
Oxygen isotopic compositions of dolomite and magnetite in Ryugu samples

| Phase | Grain ID | $\delta^{18}O$ (‰) | Error | $\delta^{17}O$ (‰) | Error | $\Delta^{17}O$ (‰) | Error |
| --- | --- | --- | --- | --- | --- | --- | --- |
| Ryugu A0203 | | | | | | | |
| Dolomite | Dolomite #6 | 32.67 | 0.98 | 15.45 | 1.15 | −1.54 | 1.35 |
| Dolomite | Dolomite #4 | 33.14 | 0.98 | 16.51 | 1.15 | −0.72 | 1.35 |
| Dolomite | Dolomite #9 | 36.29 | 1.26 | 18.29 | 1.00 | −0.58 | 1.43 |
| | *Average* | *34.03* | *2.27* | *16.75* | *1.66* | *−0.95* | *0.60* |
| | | | | | | | |
| Magnetite | Magnetite #3a | 0.08 | 1.43 | 0.74 | 1.53 | 0.70 | 1.11 |
| Magnetite | Magnetite #3b | -3.20 | 1.43 | -1.30 | 1.53 | 0.36 | 1.11 |
| Magnetite | Magnetite #5 | 6.23 | 1.43 | 5.38 | 1.53 | 2.14 | 1.11 |
| Magnetite | Magnetite #6 | 6.58 | 1.43 | 5.24 | 1.53 | 1.81 | 1.11 |
| Magnetite | Magnetite #1a | 6.47 | 1.43 | 5.07 | 1.53 | 1.71 | 1.11 |
| Magnetite | Magnetite #10 | 6.76 | 1.43 | 5.76 | 1.53 | 2.25 | 1.11 |
| Magnetite | Magnetite #11 | 5.56 | 1.43 | 5.49 | 1.53 | 2.60 | 1.11 |
| Ryugu C0192 | | | | | | | |
| Dolomite | Dolomite #C1 | 27.02 | 0.98 | 14.16 | 1.15 | 0.11 | 1.35 |
| Dolomite | Dolomite #4-1 | 25.86 | 0.98 | 14.21 | 1.15 | 0.77 | 1.35 |
| Dolomite | Dolomite #4-2 | 26.24 | 0.98 | 14.33 | 1.15 | 0.69 | 1.35 |
| Dolomite | Dolomite #3 | 27.44 | 0.98 | 15.34 | 1.15 | 1.08 | 1.35 |
| Dolomite | Dolomite #2 | 25.68 | 0.98 | 13.48 | 1.15 | 0.13 | 1.35 |
| Dolomite | Dolomite #1 | 26.98 | 0.98 | 14.02 | 1.15 | −0.01 | 1.35 |
| | *Average* | *26.54* | *0.58* | *14.26* | *0.50* | *0.46* | *0.36* |
| | | | | | | | |
| Magnetite | Magnetite #1 | 0.29 | 1.43 | 1.68 | 1.63 | 1.53 | 1.19 |
| Magnetite | Magnetite #4 | 4.39 | 1.43 | 5.02 | 1.63 | 2.73 | 1.19 |
| Magnetite | Magnetite #13b | 6.08 | 1.43 | 4.88 | 1.63 | 1.72 | 1.19 |
| Magnetite | Magnetite #8 | -0.30 | 1.43 | 2.07 | 1.63 | 2.23 | 1.19 |
| Magnetite | Magnetite #7 | 3.12 | 1.43 | 3.26 | 1.63 | 1.64 | 1.19 |
| Magnetite | Magnetite #2 | -1.57 | 1.43 | 1.02 | 1.63 | 1.84 | 1.19 |
| Magnetite | Magnetite #5 | -0.98 | 1.43 | 1.04 | 1.63 | 1.55 | 1.19 |
| Magnetite | Magnetite #12 | -0.09 | 1.43 | 2.06 | 1.63 | 2.11 | 1.19 |

**Note.** Errors are $2\sigma$.

### 3.3. Mn-Cr isotope systematics of dolomite

The observed $^{55}Mn^{+}/^{52}Cr^{+}$ secondary ion intensity ratios, and thus RSF values, of the synthetic dolomite standards changed with time during the measurements. This behavior was reported previously not only for Mn/Cr (Sugiura et al. 2010; Sugawara et al. 2024) but also for other cations such as Mg/Ca (Gabitov et al. 2013) and likely because the conditions of sample surface changed as the SIMS pits deepened. Therefore, we kept the analytical conditions identical between the standards and the Ryugu samples to accurately determine the $^{55}Mn/^{52}Cr$ ratios of the Ryugu dolomites.

We found that the RSF values of the synthetic dolomite standards ranged from 0.88 to 1.02 and increased with their Fe contents as observed by previous studies (McCain et al. 2023; Sugawara et al. 2024). Note that the RSF values reported here are the averages during single measurements. We corrected the observed $^{55}Mn^{+}/^{52}Cr^{+}$ ratios of the Ryugu dolomites to $^{55}Mn/^{52}Cr$ ratios using RSF values estimated from the correlation between the RSF values and $^{57}Fe^{+}/^{43}Ca^{+}$ ratios of the standards, and the $^{57}Fe^{+}/^{43}Ca^{+}$ ratios of the Ryugu dolomites.

The $^{55}Mn/^{52}Cr$ ratios and $\delta^{53}Cr$ values of the dolomites in Ryugu A0203 and C0192 are shown in Figure 4. They are also tabulated in Table 2 together with the RSF values used and $^{55}Mn^{+}$ and $^{52}Cr^{+}$ ion intensities in counts per second (cps). The $^{55}Mn/^{52}Cr$ ratios and $\delta^{53}Cr$ values of the dolomites in Ryugu A0203 and C0192 correlate and define separate regression lines. If these correlations represent an isochron, then the initial $^{53}Mn/^{55}Mn$ ratios, $(^{53}Mn/^{55}Mn)_0$, of the A0203 and C0192 dolomites can be calculated to be $(2.13 \pm 0.96) \times 10^{-6}$ and $(4.79 \pm 0.69) \times 10^{-6}$, respectively (errors are the 95% confidence interval). The attached error includes the uncertainties of the RSF values, and $^{55}Mn/^{52}Cr$ and $^{53}Cr/^{52}Cr$ ratios. The latter two are largely based on counting statistics. The steeper regression line of the C0192 than A02023 dolomites indicate an older age of the former. As we will discuss in Section 4.2.1, the conversion from $(^{53}Mn/^{55}Mn)_0$ to ages requires a time anchor with a well-determined absolute age and $(^{53}Mn/^{55}Mn)_0$.

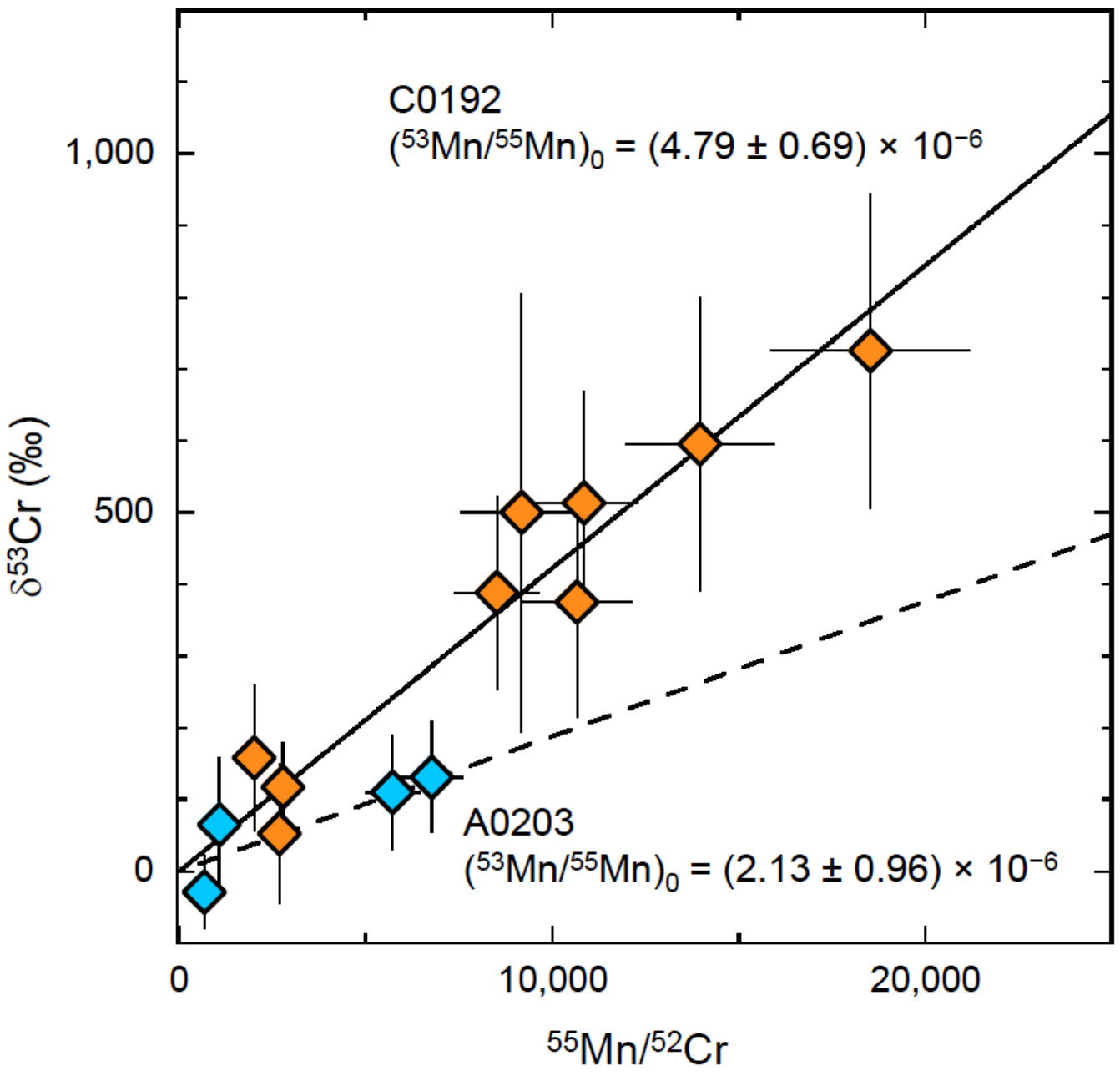

**Figure 4.** $^{53}Mn$-$^{53}Cr$ isochron diagram of the A0203 and C0192 dolomites. Errors are the 95% confidence interval. The A0203 and C0192 dolomites define separate regression lines corresponding to different $(^{53}Mn/^{55}Mn)_0$ ratios.

**Table 2**
Mn-Cr isotope data of dolomite in Ryugu samples

| Grain ID | $^{55}Mn/^{52}Cr$ | Error | $\delta^{53}Cr$ (‰) | Error | RSF | $^{55}Mn^+$ (cps) | $^{52}Cr^+$ (cps) |
|---|---|---|---|---|---|---|---|
| Ryugu A0203 | | | | | | | |
| Dolomite #13 | 672 | 79 | -29 | 50 | 0.908 | 9605 | 15.75 |
| Dolomite #15 | 6778 | 815 | 131 | 76 | 0.909 | 16986 | 2.76 |
| Dolomite #5 | 5724 | 695 | 110 | 78 | 0.906 | 14036 | 2.71 |
| Dolomite #10 | 1076 | 134 | 65 | 92 | 0.908 | 11138 | 11.40 |
| Ryugu C0192 | | | | | | | |
| Dolomite #4a_1 | 2684 | 332 | 52 | 96 | 0.935 | 6413 | 2.56 |
| Dolomite #4a_2 | 13964 | 1965 | 595 | 203 | 0.946 | 8216 | 0.62 |
| Dolomite #4b_1 | 2003 | 246 | 158 | 100 | 0.946 | 5469 | 2.89 |
| Dolomite #4b_2 | 18535 | 2626 | 725 | 218 | 0.946 | 9172 | 0.52 |
| Dolomite #3_1 | 10856 | 1428 | 513 | 155 | 0.973 | 8739 | 0.83 |
| Dolomite #3_2 | 8521 | 1094 | 388 | 133 | 0.971 | 8138 | 0.98 |
| Dolomite #1_1 | 2780 | 323 | 117 | 61 | 0.926 | 9858 | 3.83 |
| Dolomite #1_2 | 9187 | 1618 | 500 | 304 | 0.927 | 7842 | 0.92 |
| Dolomite #6 | 10660 | 1430 | 375 | 159 | 0.935 | 13512 | 1.36 |

**Notes.** Errors are the 95% confidence interval. RSF represents the Mn/Cr relative sensitivity factor defined as $(^{55}Mn^+/^{52}Cr^+)_{SIMS}/(^{55}Mn/^{52}Cr)_{true}$. The $^{55}Mn^+$ and $^{52}Cr^+$ ion intensities are represented by counts per second (cps).

### 3.4. Thermal evolution and mud convection

The simulation begins at 2 Myr and ends at 9 Myr after CAIs. Figure 5 compares temperature history at a radius of 25 km for three conditions: (i) radiogenic heating and serpentinization, but no flow (top in Figure 5), (ii) radiogenic heating, but no serpentinization, and no flow (middle), and (iii) radiogenic heating, serpentinization and flow, all active (bottom). The peak temperature in condition (i) is about 225 °C, in condition (ii), about 150 °C, but in condition (iii), about 80 °C. The no-flow conditions also take about 3.5 Myr to reach peak temperatures. Conversely, the with-flow temperature peaks early (at about 1.6 Mry after start-up) and drops off quickly. Serpentinization contributes about 70 °C, in the absence of flow. A phase transition occurs at 0 °C when ice melts.

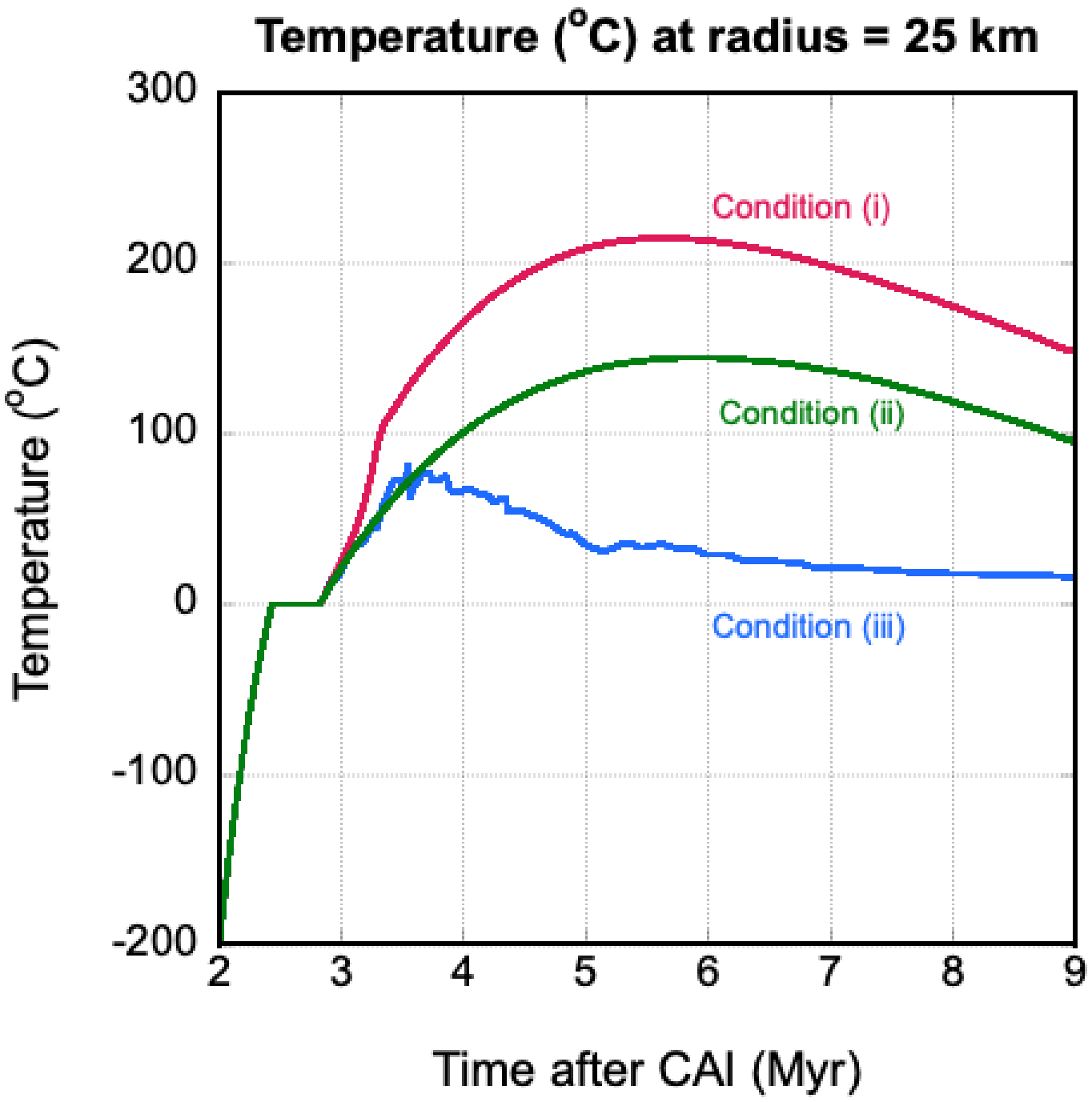

**Figure 5.** Temperature vs. time at radius = 25 km. Top two curves correspond to the case of no flow but with radiogenic heating plus serpentinization (top), and radiogenic heating only, but no flow (middle curve). They peak at about 5.6 Myr after CAIs, with top curve reaching about 225 °C, and middle curve peaking at about 150 °C. The bottom curve

corresponds to the case of radiogenic heating, serpentinization and flow, all active. It peaks early, at about 80 °C at 3.5 Myr after CAIs. Comparing curves indicates that serpentinization can add about 70 °C; most of the serpentinization occurs between about 3 and 3.5 Myr after CAIs. Mud flow is very effective at transferring heat out from the interior.

After the simulation begins (i.e., the Ryugu parent body formed), the interior heats up quickly; by ~2.45 Myr after CAIs, melting of ice crystals begins (Figure 5). It takes about another 400,000 years for the ice to melt. Serpentinization is half-finished by about 3.33 Myr and is complete by 4.0 Myr after CAIs, except in the outer ~5 km thick frozen shell, most of which never thaws in the model. Note that 3.33 Myr means 1.33 Myr after formation of the parent body, which is assumed to happen 2 Myr after CAIs. In the full flow and heating condition, the interior stays below 100 °C, throughout the simulation. Temperature rises and peaks at 3.5 Myr after CAIs, at almost 80 °C in the upwellings. Peak temperature oscillates by a few degrees C for several thousand years, then decreases to about 35 °C by 5 Myr after CAIs (Figure 5). From there it drifts down at a slower rate to about 20 °C by 9 Myr after CAIs. The curves in Figure 5 reflect the temperature vs. time at a midpoint radius on the equator and are representative of most locations in the interior. At 3.5 Myr after CAIs, average temperature in the middle region is about 65 °C (Figure 6). By 4.5 Myr after CAIs, the middle region cools to about 55 °C on average (Figure 6). The outer 5-8 km, the shell, stays frozen (which contains about 27-40% of the parent body volume).

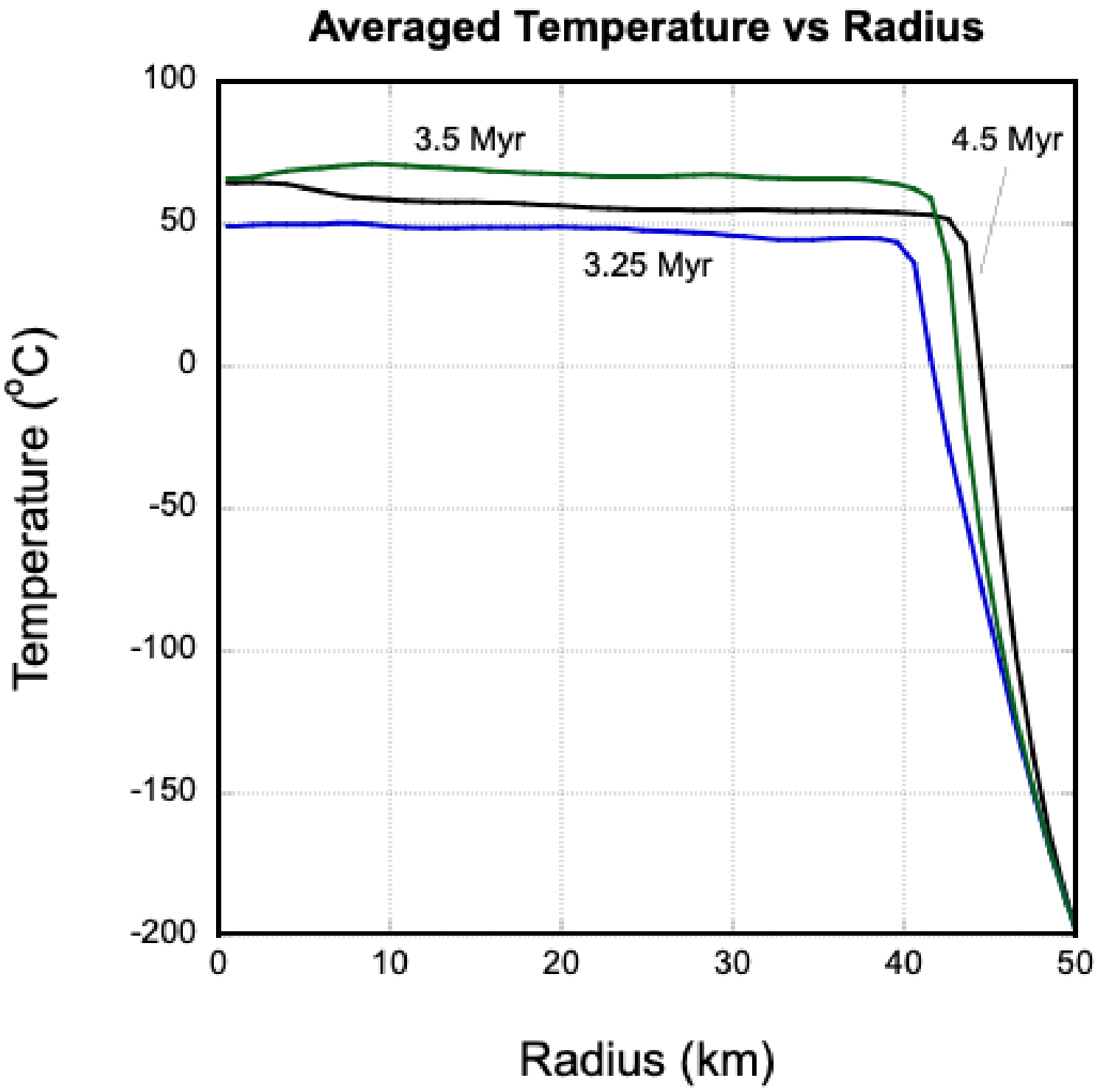

**Figure 6.** Latitudinally and longitudinally averaged temperature vs. radius at three times (condition iii), 3.25 Myr, 3.5 Myr, and 4.5 Myr after CAIs. The interior is almost uniform in temperature on average at each time, because hydrothermal mud convection efficiently stirs the interior.

After thawing of frozen mud ends, the interior heats up, and convection starts. Convection is time-dependent under the conditions of this simulation. A W/R ratio of 0.6 by mass represents a high $H_2O$ content. There is sufficient radiogenic energy release initially and serpentinization exothermic energy later, to heat the interior, melt ice and create conditions for convective motion. After convection starts, regions of warmer upwelling mud alternate with columns of colder downwelling mud (Figure 7a). Figure 8 typifies the magnitude of the variations in temperature between warm upwellings and cooler downwellings. The temperature vs. latitude at mid-range radius at all three times shows variations on the order of 10-20 °C. The period between 3.25 Myr and 4.5 Myr after CAIs is characterized by several episodes of significant convective mud flow. Although interior temperature is slowly decreasing, mud convection continues (see for example, Figure 7b). Even at 4.5 Myr after CAIs (Figure 7c), convective motion is still active. In Figure 7c, there are even smaller, multiple upwellings on top of the larger, middle region upwellings, an example of two-scale convection. The asymmetry and oscillation in the temperature field are due to the random perturbation added to the initial W/R ratio and initial temperature in each computational grid cell as well as the strong time dependence of convection in this case. The initial W/R ratio in a grid cell can change as time advances due to transport and mixing in grid cells.

(a)

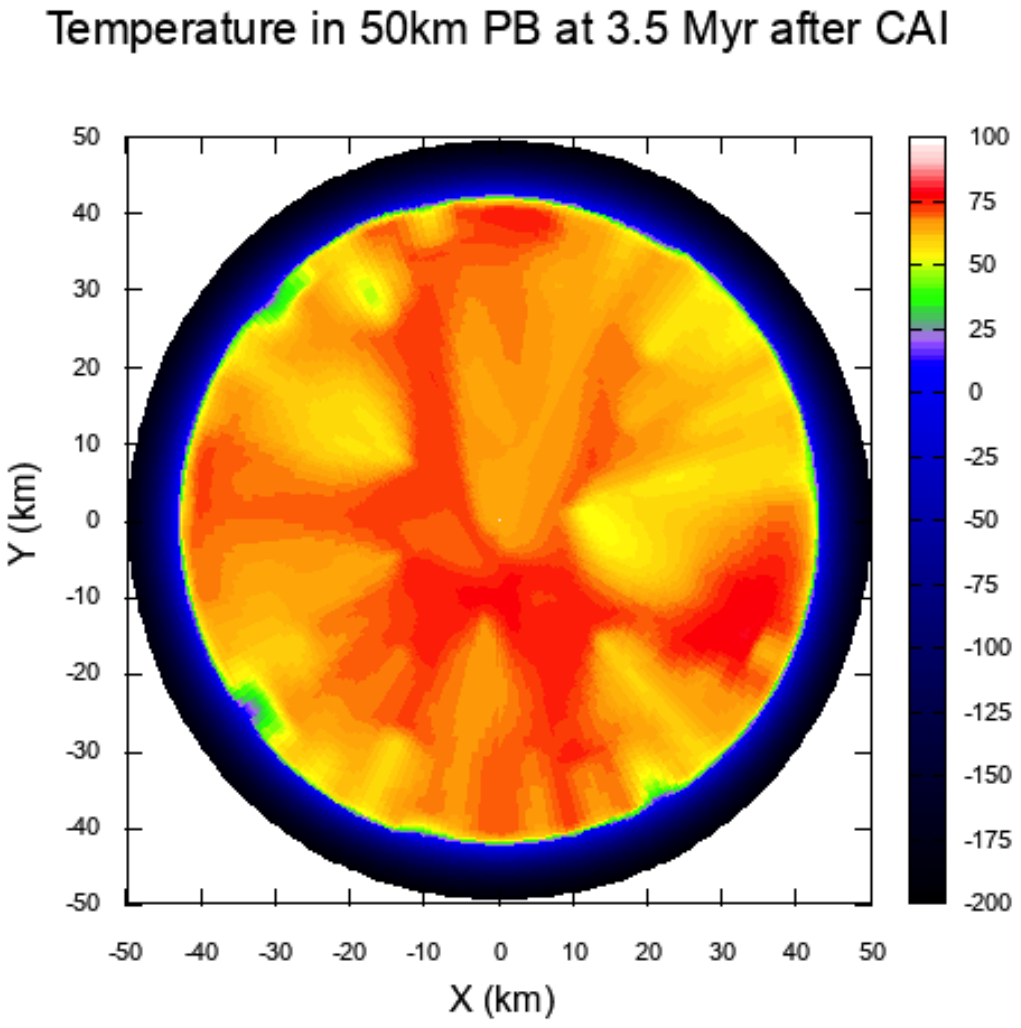

(b)

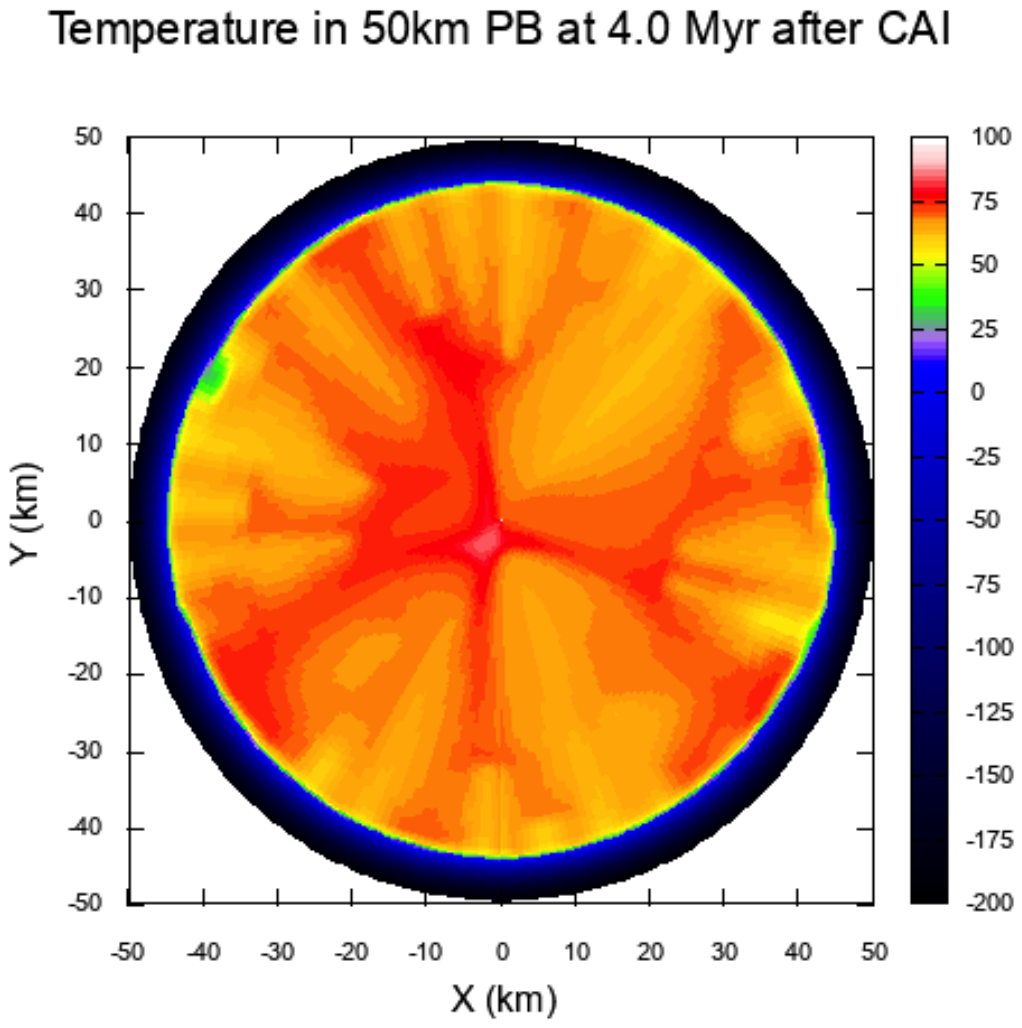

(c)

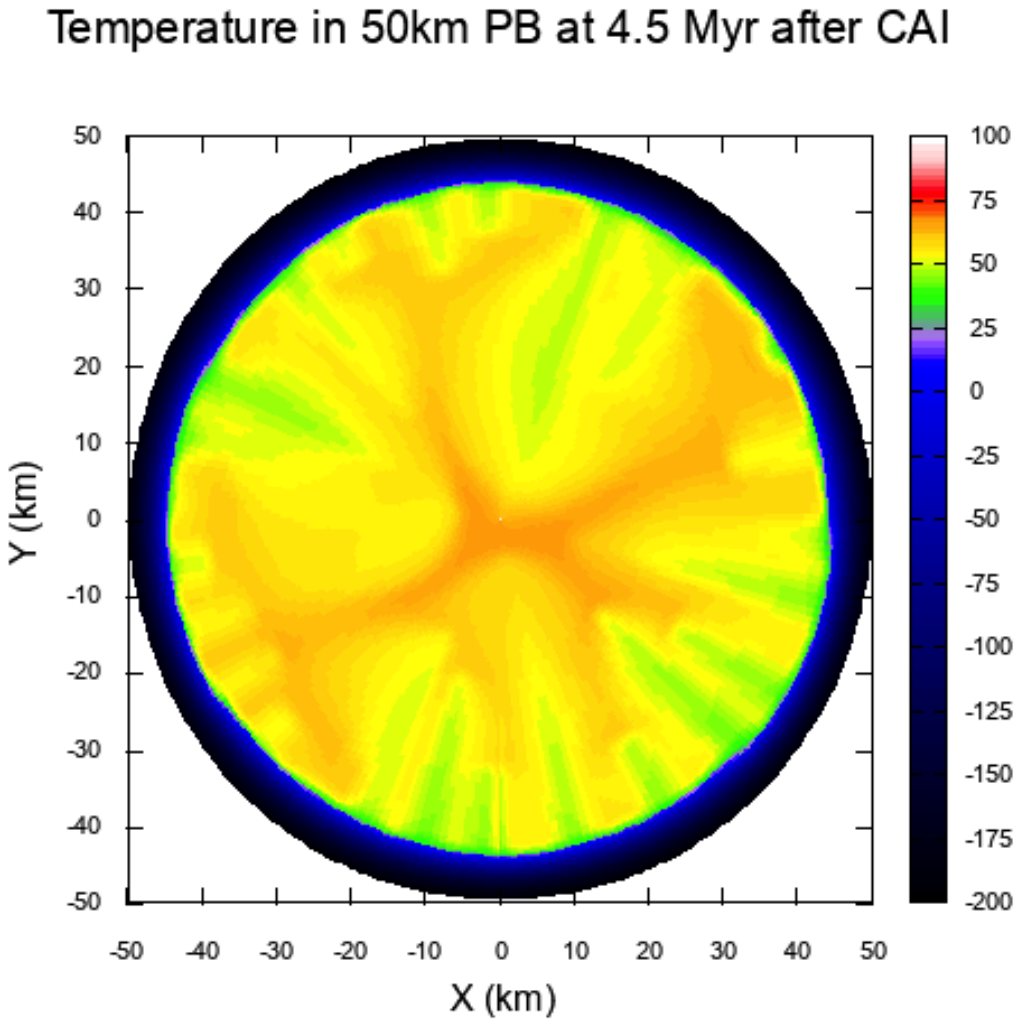

**Figure 7.** Color-coded snapshots of temperature (°C) distribution in the parent body. (a) At 3.5 Myr after CAIs, convection is already fully developed; five main active upwelling (reddish) plumes are seen. The cooler regions (green, purple) are regions of return flow, i.e., downwellings. The convective pattern is very time-dependent, characteristic of high Rayleigh number internally heated convection. The ice shell is about 5 km thick. (b) At 4.0 Myr after CAIs, the pattern seen in (a) is still apparent, but somewhat evolved. (c) By 4.5 Myr after CAIs, the interior has begun to cool, but is still warm, about 50 °C. An interesting feature is the several smaller plumes in the outer 20 km. There tend to be two to five small plumes coming off each major upwelling, seen most clearly at 4.5 Myr after CAIs (c). These represent a small scale of convection riding on the larger scale convection.

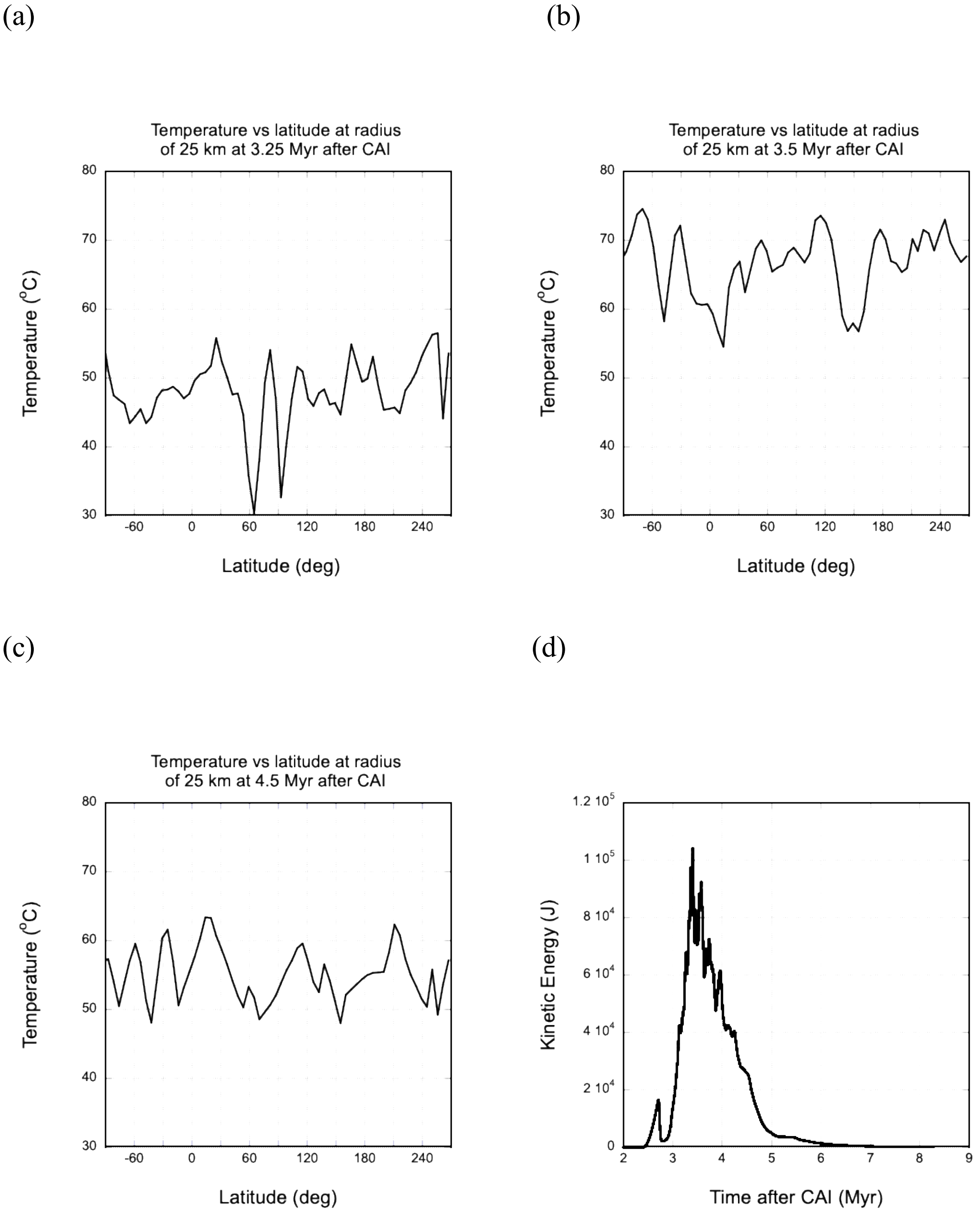

**Figure 8.** Variation of temperature at three times along a longitudinal line at mid-range radius of 25 km. (a) At 3.25 Myr, the latitudinal variation is about 10 °C except at 60 and 90 degrees, where temperature variation is over 20 °C; convection has already started. (b) By 3.5 Myr after CAIs, full-scale convection is occurring, with latitudinal variations of 10-20 °C, the largest variations corresponding to rising and sinking plumes. (c) By 4.5 Myr, variations are down to ~10 °C, convection is waning. Angle (called latitude here) is measured counterclockwise - south pole is at −90° (and 270°), north pole at 90°, equator at 0° and 180°. (d) Total kinetic energy in the body vs. time; it measures strength of fluid flow. It rises rapidly from 3.0 to 3.5 Myr after CAIs. There are several oscillations between 3.5 and 4.0 Myr after CAIs, as convection pulses as it also gradually weakens. Motion is almost gone by 5 Myr, and completely by 6 Myr after CAIs.

# 4. Discussion

## 4.1. Conditions of dolomite and magnetite formation inferred from oxygen isotopic compositions

The O-isotope data of the A0203 and C0192 dolomites make two separate clusters in the O-three-isotope plot (Figure 3a) and $\delta^{18}O$ vs. $\Delta^{17}O$ diagram (Figure 3b). The overall range of the O-isotope data obtained here is within that of previous data (Yokoyama et al. 2023a; McCain et al. 2023; Fujiya et al. 2023; Kita et al. 2024; Kawasaki et al. 2026), but the $\delta^{18}O$ values of the A0203 and C0192 dolomites are at the highest and lowest ends, respectively, and clustered at 34.03 ± 2.27‰ ($N$ = 3; 2SE) and 26.54 ± 0.58‰ ($N$ = 6; 2SE).

It should be noted that Nakamura et al. (2022) reported $\delta^{18}O$ values of up to ~40‰ for dolomite in Ryugu A0022. However, they did not account for the composition-dependent IMF related to the #Fe of the analyzed dolomites in their SIMS analyses. Therefore, the reported O-isotope data may be systematically biased and are not shown in Figure 3. Also, the data for CI chondrites by Piralla et al. (2020) are not shown in Figure 3 for the same reason.

Interestingly, the $\Delta^{17}O$ values of the A0203 dolomites tend to be lower than those of the C0192 dolomites (−0.95 ± 0.60‰ and 0.46 ± 0.36‰; 2SE, respectively). Combining the data in previous studies with this work, we can recognize an inverse correlation between $\delta^{18}O$ and $\Delta^{17}O$ values, i.e., Ryugu dolomites with higher $\delta^{18}O$ values tend to have lower $\Delta^{17}O$ values in general although this observation should be taken with caution because of the limited number of samples analyzed.

The $\Delta^{17}O$, and possibly, $\delta^{18}O$ values of aqueous fluids are expected to have decreased during progressive aqueous alteration as a result of O-isotope exchange with anhydrous rock that initially had lower $\Delta^{17}O$ (and $\delta^{18}O$) values than the fluids (Clayton & Mayeda 1984; Fujiya 2018; Marrocchi et al. 2018). Thus, dolomite with lower $\Delta^{17}O$ values likely precipitated from more evolved fluids that underwent O-isotope exchange to a greater extent.

On the other hand, the equilibrium O isotopic fractionation between water and dolomite is greater at lower temperatures, and the $\delta^{18}O$ values of dolomite are always higher than those of water, i.e., dolomite is enriched in heavier O isotopes (Zheng 1999). In other words, the difference between the $\delta^{18}O$ values of water and dolomite is larger at lower temperatures. Therefore, if the $\delta^{18}O$ of water decreased during progressive aqueous alteration, then dolomite with higher $\delta^{18}O$ values precipitated at lower temperatures.

These observations suggest that Ryugu dolomite with inverse correlation between $\delta^{18}O$ and $\Delta^{17}O$ values formed when the temperatures were decreasing, i.e., during retrograde alteration. This argument is in line with the small variation in $\delta^{13}C$ values observed for Ryugu dolomites, which suggests its formation in higher O fugacity at later stages of aqueous alteration (Fujiya et al. 2023). Yoshimura et al. (2024) inferred from Mg isotopic compositions that the precipitation of phyllosilicates occurred prior to dolomite precipitation. Recently, Kim et al. (2023) demonstrated that cycling between supersaturation and undersaturation in fluids accelerates dolomite crystal growth by orders of magnitude. This cycling may have been achieved if fluid circulation occurred in water-rich planetesimals, which can transfer internal heat to the surface of the planetesimals and play a role in efficiently cooling the planetesimals (see also Section 4.3).

The O-isotope data of the magnetite analyzed here and by previous studies also show a weak (positive) correlation between $\delta^{18}O$ and $\Delta^{17}O$ values (Figure 3d). On average, the $\Delta^{17}O$ values of the A0203 and C0192 magnetite are higher than those of the A0203 and C0192 dolomites, indicating that the magnetite formation started in the earlier stages of aqueous alteration (possibly when the temperatures were increasing) than the dolomite formation.

If dolomite and magnetite are at O isotopic equilibrium, the equilibrium temperature can be inferred from the difference between their $\delta^{18}O$. The fractionation factor, defined as $(^{18}O/^{16}O)_{dolomite}/(^{18}O/^{16}O)_{magnetite}$, can be calculated from the isotopic fractionation factor between magnetite and water (Zheng 1993) and that between dolomite and water (Zheng, 1999). Oxygen isotopic equilibrium required the same $\Delta^{17}O$ for magnetite and dolomite. As mentioned earlier, two $\Delta^{17}O$ values from the A0203 magnetite are lower than the others (Figure 9) and correspond to the polyhedral grains. One of these grains, A0203 magnetite #3b, has the same $\Delta^{17}O$ value as that of the A0203 dolomite #4 within the errors, and these grains are located close to each other (Figure 2a). Therefore, they might have formed under O isotopic equilibrium, and we could calculate the O isotopic equilibrium temperature between this magnetite-dolomite pair to be 15 (+11/−9) °C and the corresponding $\delta^{18}O$ value of water to be −1.3 (+2.9/−2.7)‰, based on the $\delta^{18}O$ difference of 36.3 ± 1.7‰. Note that for O isotopic equilibrium, the same $\Delta^{17}O$ is necessary, but not sufficient. Moreover, the $\Delta^{17}O$ values of the A0203 magnetite tend to be higher than those of the A0203 dolomite, and they only marginally overlap. Thus, this temperature estimate may not be convincing. However, the fact that the $\delta^{18}O$ values of the A0203 dolomites are the highest among the data reported so far suggests their formation at very low temperatures.

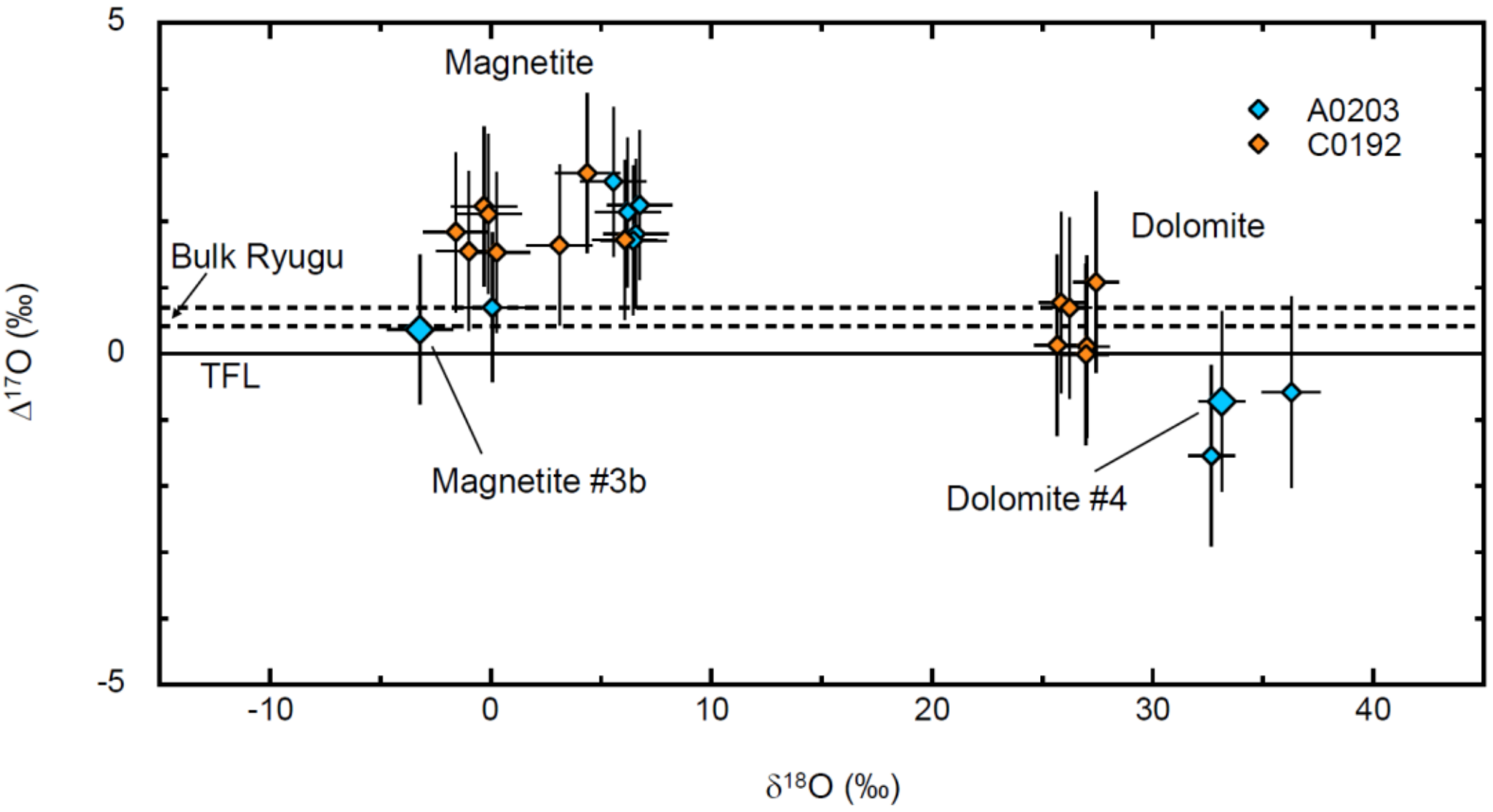

**Figure 9.** $\delta^{18}O$ vs. $\Delta^{17}O$ diagram showing the data of magnetite and dolomite in Ryugu A0203 and C0192 only. The $\Delta^{17}O$ values of the magnetite in both samples tend to be higher than those of the dolomites. The magnetite #3b and dolomite #4 in Ryugu A0203 (larger symbols) have the same $\Delta^{17}O$ within errors, and thus, they might have formed under O isotopic equilibrium.

On the other hand, the magnetite in Ryugu C0192 comprises spherulitic and radially fibrous grains, and its $\Delta^{17}O$ values are higher than those of the C0192 dolomites (Figure 9). A further complication is that spherulitic magnetite grains are suggested to have formed under non-equilibrium conditions (Dobrică et al. 2023; Aléon et al. 2024; Kita et al. 2024). Thus, the O-isotope thermometry assuming isotopic equilibrium may not be applicable. Therefore, we cannot deduce the O isotopic equilibrium temperatures from magnetite-dolomite pairs in Ryugu C0192. However, assuming the same $\delta^{18}O$ value (−1.3‰) of the water equilibrated with the A0203 dolomites, we could calculate the O isotopic equilibrium temperature between the assumed water and the C0192 dolomites, represented by dolomite #1, to be ~40 °C, based on the $\delta^{18}O$ difference of 28.3‰. Note that this temperature must be a lower limit because the $\delta^{18}O$ values of aqueous fluids likely decreased with decreasing $\Delta^{17}O$, and because the C0192 dolomites have higher $\Delta^{17}O$ values than those of the A0203 dolomites, making the assumed $\delta^{18}O$ value (−1.3‰) of the water be a lower limit. Rather, the formation temperatures of the C0192 dolomites could be as high as ~90 °C like those of the C0002 dolomites that have similar $\delta^{18}O$ (from 27 to 29‰) and $\Delta^{17}O$ (+0.4 ± 0.3‰) values (Kawasaki et al. 2026).

## 4.2. The age of Ryugu dolomites

### 4.2.1. Absolute ages and the time after the birth of the solar system

One of the most intriguing findings of this study is that the Ryugu A0203 and C0192 dolomites show different $(^{53}Mn/^{55}Mn)_0$, i.e., $(2.13 \pm 0.96) \times 10^{-6}$ and $(4.79 \pm 0.69) \times 10^{-6}$, respectively (Figure 4). Such variation in $(^{53}Mn/^{55}Mn)_0$ has not yet been recognized within individual meteorite specimens, including CI chondrites (Fujiya et al. 2013; Sugawara et al. 2024). Recently, Kawasaki et al. (2026) has also reported different $(^{53}Mn/^{55}Mn)_0$ of $(3.17 \pm 0.49) \times 10^{-6}$ and $(4.69 \pm 0.51) \times 10^{-6}$ for the Ryugu A0058 and C0002 dolomites, respectively. Interestingly, the higher $(^{53}Mn/^{55}Mn)_0$ ratios reported by Kawasaki et al. (2026) and this study are both for the Ryugu material from the chamber C (C samples). The Ryugu material from chamber C was collected at the touchdown site close to the artificial crater produced by the Hayabusa2 Small Carry-on Impactor (SCI), and thus, expected to contain subsurface material. However, there is currently no clear explanation for this relationship.

The lower $(^{53}Mn/^{55}Mn)_0$ ratio of the A0203 dolomites than that of the C0192 dolomites is in line with the formation scenario during retrograde alteration proposed in the previous section. The A0203 dolomites with lower formation temperatures are expected to have precipitated from more evolved fluids, and possibly at later stages of aqueous alteration, based on their $\delta^{18}O$ and $\Delta^{17}O$ values. The $^{53}Mn$-$^{53}Cr$ dating of the A0203 and C0192 dolomites is consistent with this scenario.

Because $^{53}Mn$ is a short-lived radionuclide, it is not possible to evaluate absolute ages, but we can calculate relative ages between samples with known $(^{53}Mn/^{55}Mn)_0$. Therefore, we need a time anchor to convert $(^{53}Mn/^{55}Mn)_0$ to absolute ages. If we use the D’Orbingy angrite meteorite with a known $(^{53}Mn/^{55}Mn)_0$ ratio of $(3.24 \pm 0.04) \times 10^{-6}$ (Glavin et al. 2004) and Pb-Pb age of 4563.37 ± 0.25 Ma (Brennecka & Wadhwa 2012), which is commonly used for $^{53}Mn$-$^{53}Cr$ dating, then we can calculate the absolute ages of the A0203 and C0192 dolomites to be 4561.1 (+2.0/−3.2) Ma and 4565.5 (+0.7/−0.8) Ma, respectively. These ages correspond to 6.2 Myr and 1.8 Myr after the birth of the solar system, i.e., the Pb-Pb age of CAIs in CV chondrites (4567.30 ± 0.16 Ma; Connelly et al. 2012) (approach (i)). The time after CAIs is important to model the thermal evolution of the Ryugu parent body because the heat source of small bodies in the early solar system is predominantly the decay energy of $^{26}Al$, and the initial $^{26}Al/^{27}Al$ ratio, $(^{26}Al/^{27}Al)_0$, of CAIs is well determined to be $\sim 5 \times 10^{-5}$ (Jacobsen et al. 2008; Larsen et al. 2011).

Note that the ages of Ryugu dolomites as the time after CAIs depends on the choice of time anchors: if we use $(^{53}Mn/^{55}Mn)_0$ of $8.09 \times 10^{-6}$ at the time of CAI formation and the half-life of $^{53}Mn$ of 3.80 Myr rather than 3.7 Myr proposed by Desch et al. (2023), then the ages of the A0203 and C0192 dolomites will change to 7.3 Myr and 2.9 Myr after CAIs, respectively (approach (ii)). Finally, because the $(^{26}Al/^{27}Al)_0$ of D’Orbingy was precisely determined to be $5.06 \times 10^{-7}$, we can calculate the $(^{26}Al/^{27}Al)_0$ at the formation time of the A0203 and C0192 dolomites to be $0.56 \times 10^{-7}$ and $3.9 \times 10^{-6}$, respectively. Then, using the $(^{26}Al/^{27}Al)_0$ of $5.25 \times 10^{-5}$ for CAIs, we obtain the ages of 7.0 and 2.6 Myr after CAIs for the A0203 and C0192 dolomites, respectively (approach (iii)). If we adopt the Pb-Pb age of CAIs, then these ages can be converted to 4560.3 and 4564.7 Ma.

These different approaches can change the time after CAIs by up to ~1 Myr and are based on different assumptions. Approach (i) relies on the homogenous distribution of $^{53}Mn$ in the solar nebula (at least within angrite and carbonaceous chondrite formation regions) and the absolute age of CAIs. Approach (ii) comes from a statistical technique using 14 achondrite data. Approach (iii) assumes the homogeneous distribution of $^{53}Mn$ and $^{26}Al$ in the solar nebula. In this study, to construct a thermal evolution model of the Ryugu parent body, we adopt approach (iii) because the most important factor that affects the thermal evolution is the $^{26}Al$ abundance and approach (iii) would be the most straightforward to deduce the time after CAIs and $(^{26}Al/^{27}Al)_0$ at the time of dolomite formation without using the Pb-Pb age of CAIs. The time after CAIs described hereafter is calculated following approach (iii).

### 4.2.2. Comparison with carbonate ages of Ryugu and carbonaceous chondrites obtained by previous studies

Here we compare our dolomite ages with those previously reported for Ryugu samples and other carbonaceous chondrites (Figure 10). Kawasaki et al. (2026) reported the ages of 2.7 (+0.6/−0.6) Myr and 4.8 (+0.9/−0.8) Myr after CAIs for the Ryugu C0002 and A0058 dolomites, respectively. The former is very close to our data for the C0192 dolomites (2.6 (+0.8/−0.7) Myr after CAIs) and the latter is intermediate between our data for the A0203 and C0192 dolomites, although the age of the A0203 dolomites has relatively large uncertainty (7.0 (+3.2/−2.0) Myr after CAIs). Thus, dolomite apparently did not grow in all parts of the Ryugu parent body synchronously but has a range of formation ages. As mentioned earlier, we interpret this range as a cooling history of the Ryugu parent planetesimal. Moreover, these observations indicate prolonged aqueous alteration in the Ryugu parent body for at least a few Myr. The reason that dolomite did not form synchronously is unclear. Nevertheless, as we will discuss in Section 4.3, the thermal history of each mud particle in the Ryugu parent planetesimal and the cycle of supersaturation and undersaturation in fluids may have been diverse, which could control the timing of dolomite crystallization.

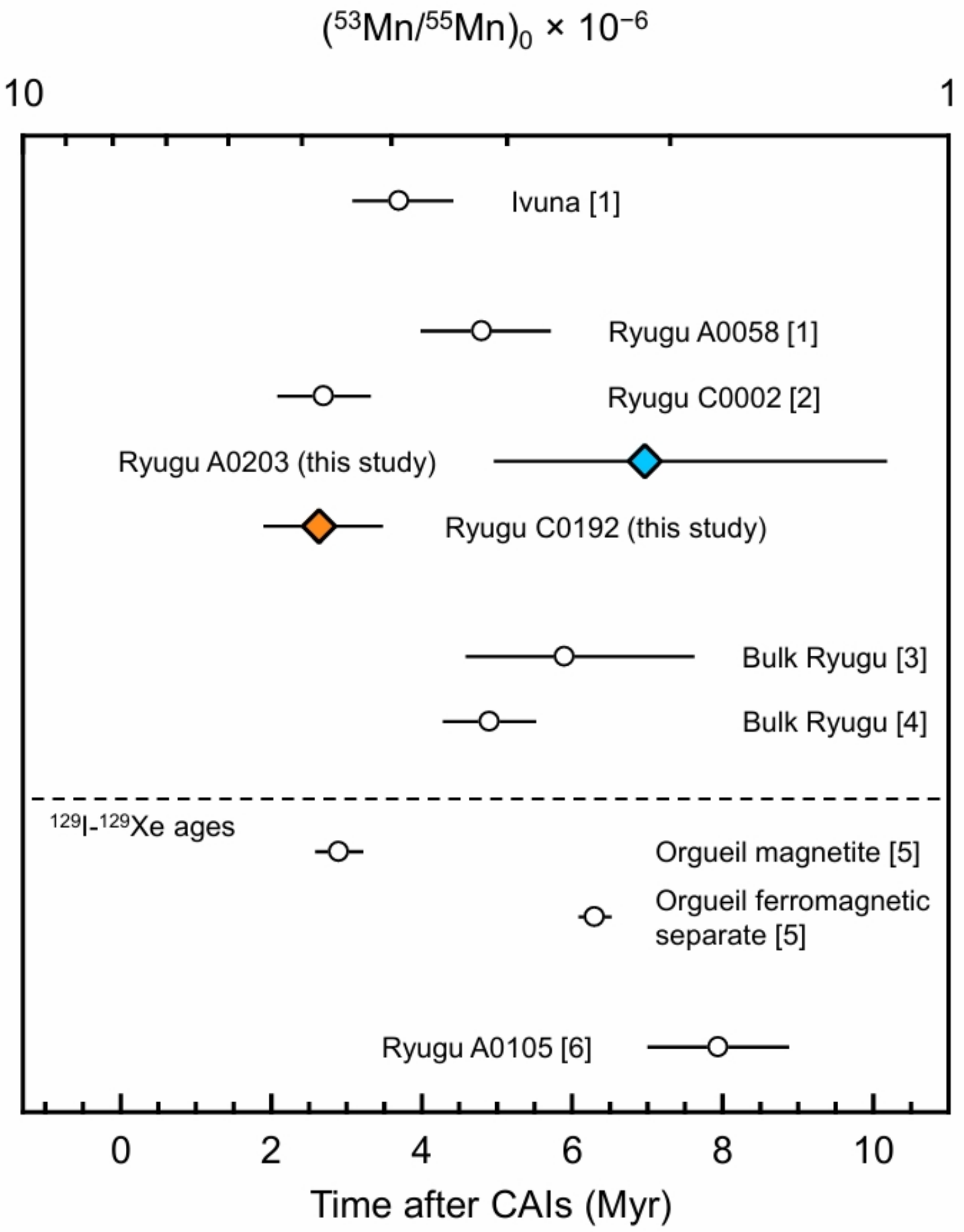

**Figure 10.** $^{53}Mn$-$^{53}Cr$ ages represented by the time after CAIs and corresponding $(^{53}Mn/^{55}Mn)_0$ ratios of dolomite in Ryugu samples and the Ivuna CI chondrite. Also shown are $^{129}I$-$^{129}Xe$ ages of whole-rock Ryugu particles as well as magnetite and ferromagnetic separates from the Orgueil CI chondrite. Data sources: [1] Sugawara et al. (2024) [2] Kawasaki et al. (2026) [3] Yokoyama et al. (2023b) [4] Tanaka et al. (2024) [5] Pravdivtseva et al. (2018). [6] Crowther et al. (2026).

McCain et al. (2023) measured the $^{53}Mn$-$^{53}Cr$ ages of dolomite (dominant), breunnerite, and calcite in Ryugu A0037 and A0060. They obtained ages as old as 4566.5 (+0.4/−0.4) Ma that corresponds to 0.8 Myr after CAIs. However, the validity of the RSF values they used in their SIMS measurements has been questioned by Sugawara et al. (2024), and therefore, such old ages need to be examined in more detail. Nakamura et al. (2022) also reported the age of 3.4 (+1.0/−0.8) Myr after CAIs for the Ryugu A0022, A0033 and C0008 dolomites. Again, due to the RSF issue, these ages should be treated with caution. Thus, these data are not shown in Figure 10.

On the other hand, Yokoyama et al. (2023b) and Tanaka et al. (2024) acquired $^{53}Mn$-$^{53}Cr$ data on whole-rock Ryugu samples using Thermal Ionization Mass Spectrometry (TIMS). They measured the $^{53}Cr/^{52}Cr$ and $^{55}Mn/^{52}Cr$ ratios of individual Ryugu particles and obtained the $(^{53}Mn/^{55}Mn)_0$ ratios of $(2.6 \pm 0.7) \times 10^{-6}$ and $(3.12 \pm 0.34) \times 10^{-6}$ corresponding to 5.9 (+1.7/−1.3) and 4.9 (+0.6/−0.6) Myr after CAIs, respectively. These values agree with each other within uncertainties and are also within the range of ages obtained using SIMS. However, since Kawasaki et al. (2026) and our study reveal that dolomites in different Ryugu particles could have different ages, what events the whole-rock ages record is obscure.

The $^{53}Mn$-$^{53}Cr$ ages of dolomite in CI chondrites such as Orgueil and Ivuna have been measured extensively by previous studies (Endress et al. 1996; Hoppe et al. 2007; Fujiya et al. 2013; Steele et al. 2017; Visser et al. 2020). These ages likely include systematic bias due to the RSF issue. Currently the most reliable age would be obtained by Sugawara et al. (2024) who used the dolomite standards and carefully treated the RSF issue. They reported the $(^{53}Mn/^{55}Mn)_0$ of $(3.95 \pm 0.49) \times 10^{-6}$ and the corresponding age of 3.7 (+0.7/−0.6) Myr after CAIs for the Ivuna dolomites, which are intermediate between the ages of the Ryugu A0203 and C0192 dolomites. Note that the $^{129}I$-$^{129}Xe$ ages of the pure magnetite separates from Orgueil are $4564.3 \pm 0.3$ Ma corresponding to the age of 2.9 Myr after CAIs while ferromagnetic separates are younger than the magnetite by 3.4 Myr although the iodine carrier phase(s) is unclear (Pravdivtseva et al. 2018). The former is consistent with the $^{53}Mn$-$^{53}Cr$ age of the C0192 dolomites, and the younger age of the ferromagnetic separates may suggest prolonged aqueous alteration in the CI chondrite parent body like that in the Ryugu parent body. Recently, Crowther et al. (2026) reported an $^{129}I$-$^{129}Xe$ age of $7.94 \pm 0.92$ Myr after CAIs for whole-rock Ryugu A0105, which is similar to the young $^{53}Mn$-$^{53}Cr$ age of the A0203 dolomites. Finally, the $^{53}Mn$-$^{53}Cr$ ages of carbonates in other carbonaceous chondrites such as CM, CR, and ungrouped carbonaceous chondrites, and hydrated clasts in other meteorites are largely from 3 to 5 Myr after CAIs, within the range of the A0203 and C0192 dolomites (Lee et al. 2025).

## 4.3. Thermal evolution and internal structure of the Ryugu parent planetesimal

The older Ryugu dolomite ages obtained by Kawasaki et al. (2026) and our study are 2.6-2.7 Myr after CAIs. Based on the ages and formation temperatures of the dolomite, Kawasaki et al. (2026) back-calculated the accretion time of the Ryugu parent body using numerical simulation of thermal evolution. They concluded that the Ryugu parent body formed within 2 Myr after CAIs. This accretion time is earlier than the typical ages of chondrules (Fukuda et al. 2022 and references within), which may explain the scarcity of chondrules in Ryugu samples.

The numerical simulation of the thermal evolution by Kawasaki et al. (2026) was based on simple heat conduction (i.e., no flow) and $^{26}Al$ decay as a heat source. The peak temperatures predicted by their model are as high as 250 °C for a planetesimal of 20 km in radius. However, the peak temperatures, with no flow, are expected to be much higher for larger planetesimals. The size of the original Ryugu parent planetesimal has not been precisely constrained, but was likely ~100 km in diameter based on (i) the total mass of Eulalia asteroid family, one of the putative asteroid families from which Ryugu was derived (Walsh et al. 2013; Sugita et al. 2019), (ii) collisional and dynamical evolution models of the main belt asteroids (Bottke et al. 2005; Morbidelli et al. 2009), (iii) the size-frequency distribution (SFD) of the main belt asteroids after removing asteroid collisional families (Delbo et al. 2017; 2019), and (iv) models of planetesimal formation from pebble clouds (Klahr & Schreiber 2020). On the other hand, there is no geochemical or mineralogical evidence for such high peak temperatures for Ryugu samples (Yokoyama et al. 2023a; Nakamura et al. 2023). The lack of evidence for high peak temperatures is unlikely to be due to the sampling bias of Ryugu samples among Ryugu surface material or asteroids in Polana-Eulalia family complex. Namely, (i) the absorption band position at ~2.7 μm of hydroxyl-bearing minerals is uniform across the Ryugu surface, indicating a relatively homogeneous phyllosilicate composition (Kitazato et al. 2019), and (ii) the New Polara and Eulalia family asteroids have similar spectral properties from near-ultraviolet to visible wavelengths (de León et al. 2016; Tatsumi et al. 2022).

Given the presumably high W/R ratios (~0.6 by mass) of Ryugu samples (Nakamura et al. 2023), the Ryugu parent body likely underwent a large-scale fluid flow. The fluid flow within the Ryugu parent body is also suggested by the isotopic heterogeneities between individual Ryugu particles (Yokoyama et al. 2023b). While the estimated accretion time seems robust whether a large-scale fluid flow occurred or not, the thermal evolution after ice melted and liquid water was available is affected by fluid flow which can transfer heat much more effectively than by conduction.

Neumann et al. (2021) developed a thermal model for the Ryugu parent planetesimal, incorporating porosity evolution through hot pressing. They compared the calculated porosity change with the microporosity measured on the Ryugu surface (Grott et al. 2019). Assuming that fragments from all depths of the parent planetesimal were accumulated during its disruption to form the rubble pile asteroid Ryugu (Sugita et al. 2019), Neumann et al. (2021) argued that the Ryugu parent planetesimal most likely formed within 2-3 Myr after CAIs and had a radius of only a few km. The inferred planetesimal size is significantly smaller than those estimated by subsequent studies, including the present work. Another possibility would be that Ryugu is derived from an outer, porous layer of a big parent planetesimal that has a well-compacted interior. Nakamura et al. (2023) provided thermal evolution models using physical properties, W/R ratios, and ages of aqueous alteration measured from Ryugu samples. Their preferred models suggest a parent body with a radius of 50 km, which is set by assuming that Ryugu was derived from Eularia asteroid family, that accreted at 1.8-2.9 Myr after CAIs depending on W/R ratios. They did not take fluid flow into account.

Tang et al. (2023) considered thermal effects of hydrothermal convection in their thermal evolution model to investigate the widespread low-temperature aqueous alteration recorded by Ryugu samples. They concluded that such alteration could have occurred either in small (e.g., 5 km in radius) planetesimals or highly permeable, poorly-lithified larger planetesimals formed at ~1 Myr after CAIs. Kimura et al. (2026) developed a comprehensive thermal evolution model that incorporates accretional growth, parameterized hydrothermal convection, and internal differentiation. Their simulations suggest that the thermal evolution recorded by Ryugu samples can be reproduced by parent planetesimals with radii of several tens to several hundred km formed at approximately 2 Myr after CAIs. Arakawa et al. (2026) also developed a thermal evolution model assuming that the Ryugu parent planetesimal formed by the accretion of dust aggregates (pebbles). They assumed that a pebble-pile core formed after accretion, and that heat transport was enhanced by pore-water circulation. Using newly obtained formation ages and temperatures of Ryugu dolomite (Kawasaki et al. 2026), they concluded that Ryugu's parent body accreted before 2 Myr after CAIs and that the constituent pebbles were smaller than a few millimeters. Tang et al. (2023), Kimura et al. (2026), and Arakawa et al. (2026) considered the effect of fluid flow by enhancing the effective thermal conductivity of planetesimals.

In contrast to these 1-D thermal evolution models, our 2-D numerical simulation assumed that the Ryugu parent body was composed of an unconsolidated mixture of rock grains and ice crystals, and that these components behaved as mud and caused convective flow throughout the parent body. Our simulation of mud convection in the Ryugu parent body demonstrates how drastically the thermal evolution after ice melting changes with flow (Figure 5). The impact of heat transport by convection is dramatic. Convection is clearly an efficient transporter of heat to the surface, lowering the temperatures by about 200 to 250 °C relative to no-flow conditions. Although the effect of fluid flow has been argued by previous studies, e.g., Tang et al. (2023), Kimura et al. (2026), and Arakawa et al. (2026), a secondary consequence of mud convection would be the presence of diverse lithologies within millimeter-sized Ryugu samples (Nakamura et al. 2023).

Not only the peak temperatures but also the time to reach peak temperatures drastically change with flow (Figure 5). Without flow, temperatures increase until >5 Myr after CAIs, and in the case without flow and serpentinization, the temperatures will peak even later. In contrast, in the case with flow, the temperature at a midpoint radius of 25 km on the equator (i.e., in the largest fraction of the parent body volume) will already peak at ~3.5 Myr after CAIs. Note that 3.5 Myr after CAIs is close to the older ages of Ryugu dolomites, and fine tuning of the model parameters, such as the initial/ambient temperature, accretion time, W/R ratio, and kinetics or reaction heat of serpentinization, could make these the two times closer. Therefore, this scenario is consistent with dolomite formation during retrograde alteration as inferred from O isotopic compositions. At 3.5 Myr after CAIs, the temperatures at radius of 25 km are <80 °C (Figure 8b). These values are consistent with the O isotopic equilibrium temperatures estimated for the older Ryugu dolomites (92 ± 21 °C for Ryugu C0002; Kawasaki et al. (2026) and >40 °C, possibly as high as ~90 °C, for Ryugu C0192; this study). Furthermore, our model shows that the parent body cools gradually but keeps warm for several Myr with the temperature being ~20 °C at ~7 Myr after CAIs (the age of the younger dolomites in Ryugu A0203), which is consistent with the O isotopic equilibrium temperatures of 15 (+11/−9) °C estimated for the A0203 dolomites. Thus, dolomite can also form at later stages of aqueous alteration.

As water gets consumed in the chemical reactions, the effective calculated viscosity increases significantly, flow will become weaker, and the particles eventually become more or less locked in place, approximating lithification. In the case of our simulation shown here, this lithification occurs at 5-6 Myr after CAIs (Figure 8d) and approximately ~30 °C. This approximation represents the suppression of particle motion, but does not explicitly account for the formation of interparticle bonds, such as sintering necks, that may hold the particles together in lithified, high-porosity materials. Modeling the formation of such interparticle bonds is beyond the scope of the present study.

Although water was consumed during aqueous alteration, some remained. Analyses of Ryugu samples have confirmed multiple episodes of aqueous alteration as well as the presence of evaporites (Matsumoto et al. 2024; Iizuka et al. 2025), suggesting that the unconsumed water eventually froze (and that some was likely lost through evaporation). Aqueous alteration was subsequently reactivated by an external energy input, most likely resulting from the impact processes that formed a rubble-pile asteroid Ryugu. The remaining water and ice appear to have been lost during these impact events.

Samples taken from the middle region could exhibit significantly different temperature histories, as indicated in Figures 8a-c, depending on where they primarily resided. This observation may explain the variety in alteration degrees of Ryugu samples and the nature of Ryugu samples as breccia with diverse clasts (Nakamura et al. 2023; Yamaguchi et al. 2023). Upwelling plumes could be up to 30 °C warmer than downwelling plumes (Figures 7 and 8). Volume of upwellings vs. downwellings is approximately evenly divided.

We also calculated the cases for (a) a planetesimal with a lower W/R ratio of ~0.275 and (b) a larger planetesimal of 100 km in radius with a W/R of 0.6. The results are given in Appendix. Briefly, in the planetesimal with a lower W/R ratio (a), peak temperature is higher due to a larger amount of $^{26}Al$ and a lower amount of ice. The peak temperature in condition (i) with radiogenic heating and serpentinization, but no flow is about 570 °C. In condition (ii) with radiogenic heating, but no serpentinization, and no flow, it is about 320 °C, but in condition (iii) with radiogenic heating, serpentinization and flow, all active, it is less than 200 °C, and only in the very low volume core region. The no-flow conditions also take several Myr to reach peak temperatures. Conversely, the with-flow temperature peaks early and drops off quickly. Serpentinization contributes about 250 °C, in the absence of flow. In the larger planetesimal (b), the peak temperature is about 20 °C higher than for the 50 km radius planetesimal. Convection is stronger; an upwelling plume even breaches through the ice shell in one location, near the north pole. The ice shell is thinner, about 2-4 km thick, depending on time. Most of the internal dynamics occur over only about a 2.5 Myr interval. Overall, these two simulations can also explain the geochemical data of Ryugu samples. It seems difficult to constrain the size of the parent planetesimal.

In our model, the formation of a rocky core depends on the presence of coarse particles that can settle out of the mud. Mudball models of Ceres and Enceladus both show a core formation (Schubert et al. 2007; Travis & Schubert 2015; Bland & Travis 2017; Travis et al. 2018). In these models, coarse particles were assumed in a roughly 60/40 CM chondrite-like volumetric partitioning between fines and coarse. In our model of the Ryugu parent planetesimal, all particles are assumed to be fines (~1 μm or smaller), and therefore, no core formation occurs. Note, however, that observations by the MASCam instrument on the MASCOT lander revealed bright, millimeter-sized inclusions embedded in a dark matrix on Ryugu, with an abundance of up to 10% in some boulders (Jaumann et al. 2019). This observation suggests that the returned samples may not be fully representative of the entire asteroid Ryugu. Although these coarse particles could have been an important constituent of the parent body, our experience from mudball modeling with a very small fraction of coarse particles suggests that the resulting core is small, typically accounting for less than 1% of the total body volume. Furthermore, because of the weak gravity of small bodies, even 10-20 μm particles remain suspended in the mud for millions of years, with little settling until mud convection has significantly diminished. Therefore, such particles can be considered effectively as fines in this study.

Finally, future 3-D simulations will reveal if the 2-D convective pattern holds at least qualitatively for three dimensions, similar to that seen in Travis & Schubert (2005). Typically, plume-like patterns seen in 2-D are projections onto a 2-D slice of multiple plumes seen in 3-D simulations. The important results, such as the peak and average temperatures, are expected to change little.

In summary, to explain (i) the dolomite ages ranging from 2.6-2.7 to ~7 Myr after CAIs, (ii) dolomite formation during retrograde alteration, and (iii) the modest peak temperatures (but the peak temperatures of the Ryugu parent body are not accurately constrained), we must take convective flow into account. Therefore, we conclude that mudball-like planetesimals occurred, probably in the distal solar system (Hopp et al. 2022; Nakamura et al. 2023; Spitzer et al. 2024), within 2 Myr after CAIs. In models with no flow, the peak temperatures seem too high, and they are reached too late.

## 4.4. Implications for the planetesimal formation in the early solar system

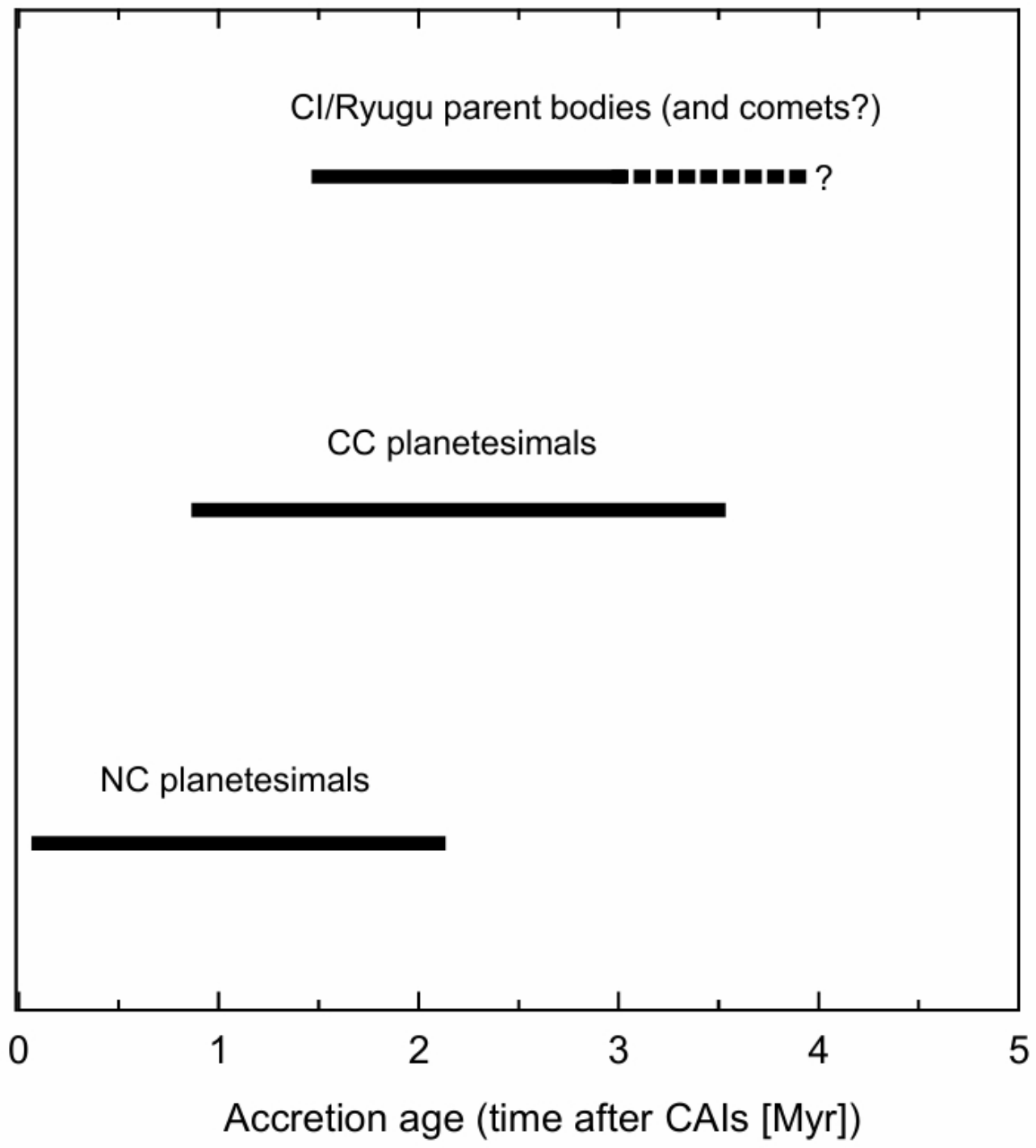

**Figure 11.** Differences in the accretion ages of meteorite/Ryugu parent bodies. This diagram is based on the oldest and youngest estimates of the accretion ages as follows. NC: the older limit comes from the $^{182}Hf$-$^{182}W$ ages and thermal models of iron meteorites with NC-like Mo isotopic compositions (Kruijer et al. 2014; 2017). The younger limit is constrained by the $^{26}Al$-$^{26}Mg$ ages of chondrules (Siron et al. 2021) and $^{53}Mn$-$^{53}Cr$ ages of secondary fayalite produced during metasomatic alteration (Doyle et al. 2015) in ordinary chondrites, and thermal models (Sugiura and Fujiya 2014). CC: the older limit also comes from the $^{182}Hf$-$^{182}W$ ages and thermal models of iron meteorites with CC-like Mo isotopic compositions (Kruijer et al. 2014; 2017). The younger limit is estimated from the $^{26}Al$-$^{26}Mg$ ages of chondrules in CR chondrites (Nagashima et al. 2014; Schrader et al. 2017; Tenner et al. 2019) and thermal models (Sugiura and Fujiya 2014). CI/Ryugu parent bodies (and comets?): the older limit is inferred from the $^{53}Mn$-$^{53}Cr$ ages of Ryugu dolomites and thermal models (this study). The younger limit is put by the $^{26}Al$-$^{26}Mg$ ages of chondrule-like objects in comet 81P/Wild2 samples (Ogliore et al. 2012; Nakashima et al. 2015; Zhang et al. 2024).

The timing and duration of planetesimal formation as constrained from analyses of extraterrestrial samples (Figure 11) can provide insights into the evolution of protoplanetary disks. Combing the accretion time of meteorite parent bodies, it seems that planetesimal formation started almost simultaneously with CAIs (NC source region) and within ~1 Myr after CAIs (CC source region other than CI/Ryugu parent planetesimals) in spatially separated regions in the solar nebula. Planetesimal formation lasted for at least 2 Myr and 2.5 Myr in NC and CC (other than CI/Ryugu parent planetesimals) source regions, respectively.

Our study reveals that the Ryugu (and possibly, CI chondrite) parent planetesimal(s) formed within 2 Myr after CAIs. These planetesimals possibly originated from a source region distinct from those of the other meteorite groups (Hopp et al. 2022; Spitzer et al. 2024). Samples from comet 81P/Wild2 have anhydrous minerals with O isotopic systematics similar to those in Ryugu samples and CI chondrites (Kawasaki et al. 2022 and references therein), which implies a genetic link between the CI/Ryugu parent planetesimals and comets. Chondrule-like objects in comet 81P/Wild2 samples have no resolvable $^{26}Mg$ excess from $^{26}Al$ decay, and their formation ages are inferred to be later than 3.0 Myr after CAIs (Ogliore et al. 2012; Nakashima et al. 2015; Zhang et al. 2024). Assuming the CI/Ryugu parent planetesimals and comet 81P/Wild2 formed in the same source region, planetesimal formation in this region may have lasted for millions of years, although the planetesimal formation duration in this region is not accurately determined (Figure 11).

Note that comet 81P/Wild2 samples apparently do not show the evidence for aqueous alteration (Zolensky et al. 2006; 2024). We speculate that in the source regions of CI/Ryugu parent planetesimals and comets, early formed planetesimals like the Ryugu parent planetesimal underwent extensive aqueous alteration induced by liquid water being available, whereas in late formed planetesimals like comet 81P/Wild2, water remained frozen due to the limited amounts of $^{26}Al$ and caused little interaction among water, rock, and organic matter. However, we note that further study is needed to clarify the relationship between CI/Ryugu parent planetesimals and comets.

Our study also has important implications for recent paleomagnetic studies of Ryugu samples (Nakamura et al. 2023; Sato et al. 2022, 2026; Maurel et al. 2024; Mansbach et al. 2024). Magnetic fields are widely recognized as key drivers of protoplanetary disk evolution (for a review, see Weiss et al. 2021), and paleomagnetic measurements of meteorites provide a unique opportunity to constrain the magnetic field strength in the solar nebula. Our thermal modeling (see Section 3.4) indicates that a metallic core did not form in Ryugu’s parent body, suggesting that the Ryugu samples may record nebular magnetic fields (if present) rather than internally generated fields. In particular, magnetite in the Ryugu samples should have recorded the ambient nebular field at the time of its formation through chemical remanent magnetization. Our study suggests that Ryugu magnetite formed concurrently with, or even prior to, dolomite, as indicated by its higher $\Delta^{17}O$ values compared to those of dolomite (see Section 4.1). Therefore, Ryugu magnetite most likely constrains the nebular field strength in the distal solar system at ~ 2-3 Myr after CAI formation (see also Mansbach et al. 2024). To date, whether the magnetite indicates a strong or weak/null nebular field remains debated (Nakamura et al. 2023; Sato et al. 2022, 2026; Maurel et al. 2024; Mansbach et al. 2024) and warrants further investigation.

## Conclusions

We analyzed three Ryugu particles: A0203, C0022, and C0192. The SEM and TEM observations revealed that these Ryugu samples contain carbonate grains, some of which are large euhedral grains that comprise intergrowths of multiple crystals. Although Ryugu C0022 does not contain dolomite grains sufficiently large for *in-situ* isotope-analyses, we successfully obtained O isotopic compositions of dolomite and magnetite, and $^{53}Mn$-$^{53}Cr$ radiometric ages of dolomite in Ryugu A0203 and C0192.

We found that the $\delta^{18}O$ values of the A0203 and C0192 dolomites are clustered at 34.03 ± 2.27‰ ($N = 3$; 2SE) and 26.54 ± 0.58‰ ($N = 6$; 2SE), respectively. The $\Delta^{17}O$ values of the A0203 dolomites tend to be lower than those of the C0192 dolomites (−0.95 ± 0.60‰ and 0.46 ± 0.36‰; 2SE, respectively). Combining previous analyses with our data, we found that the $\delta^{18}O$ values in Ryugu samples are inversely correlated with $\Delta^{17}O$. This relationship suggests a dolomite formation during retrograde alteration in the Ryugu parent planetesimal. The O-isotopic equilibrium temperatures between dolomite and magnetite are 15 (+11/−9) °C for Ryugu A0203 and >40 °C (possibly as high as 90 °C) for Ryugu C0192, and the $^{53}Mn$-$^{53}Cr$ ages of dolomites in Ryugu A0203 and C0192 are 7.0 (+2.0/−3.2) Myr and 2.6 (+0.7/−0.8) Myr after CAIs, respectively. This temperature-age relationship is consistent with the scenario of dolomite formation during retrograde alteration.

The older $^{53}Mn$-$^{53}Cr$ age of the dolomites in our Ryugu samples indicates that the Ryugu parent planetesimal must have accreted within 2 Myr after CAIs. However, such an early accretion associated with a high $^{26}Al$ abundance would result in peak temperatures of 250 °C or higher in the parent planetesimal in the absence of an effective cooling mechanism of the interior of a planetesimal, which is not compatible with the observation of Ryugu samples. To reconcile the predicted high peak temperatures with the observation of Ryugu samples, we need to invoke some mechanism for effectively transferring internal heat to the outer part the parent planetesimal. Therefore, we modelled mud convection in planetesimals and showed that modest peak temperatures can be achieved if we take convective flow into account.

Based on our geochemical data and model calculations, we argue that mudball-like planetesimals occurred as early as 2 Myr after CAI, probably in the distal solar system.

## Acknowledgements

We thank Peter Hoppe (Max Planck Institute for Chemistry), Billy Smith, and Colin How (University of Glasgow) for help with the NanoSIMS, FIB, and TEM work, respectively, and Masahiko Sato for fruitful discussion on the paleomagnetic records of Ryugu samples. We appreciate the anonymous reviewer for constructive comments that have significantly improved the quality of this paper. This work was supported by JSPS KAKENHI Grant Numbers JP22H01279 (WF), JP22K1874 (TU), JP23H00143, and JP23K25923 (SO). ML acknowledges support from the UK Science and Technology Facilities Council through grant ST/W001128/1.

# Appendix A

## Oxygen isotopic compositions of Ryugu dolomites

We tabulated the O isotopic compositions of Ryugu dolomites that were corrected for instrumental mass fractionation (IMF) by taking Mn contents into account.

**Table 3**
Oxygen isotopic compositions of dolomite in Ryugu samples corrected for IMF using #(Fe+Mn)

| Grain ID | $\delta^{18}O$ (‰) | Error | $\delta^{17}O$ (‰) | Error | $\Delta^{17}O$ (‰) | Error | #Fe | #(Fe+Mn) |
|---|---|---|---|---|---|---|---|---|
| Ryugu A0203 | | | | | | | | |
| Dolomite #6 | 29.64 | 0.98 | 13.91 | 1.15 | −1.51 | 1.35 | 0.0769 | 0.187 |
| Dolomite #4 | 29.79 | 0.98 | 14.81 | 1.15 | −0.69 | 1.35 | 0.0677 | 0.175 |
| Dolomite #9 | 32.65 | 1.26 | 16.44 | 1.00 | −0.54 | 1.43 | 0.0642 | 0.187 |
| *Average* | *30.70* | *1.96* | *15.05* | *1.49* | *−0.91* | *0.60* | | |
| Ryugu C0192 | | | | | | | | |
| Dolomite #C1 | 23.84 | 0.98 | 12.54 | 1.15 | 0.14 | 1.35 | 0.0734 | 0.187 |
| Dolomite #4-1 | 22.51 | 0.98 | 12.50 | 1.15 | 0.80 | 1.35 | 0.0694 | 0.186 |
| Dolomite #4-2 | 23.15 | 0.98 | 12.75 | 1.15 | 0.71 | 1.35 | 0.0713 | 0.176 |
| Dolomite #3 | 24.31 | 0.98 | 13.74 | 1.15 | 1.11 | 1.35 | 0.0717 | 0.179 |
| Dolomite #2 | 22.82 | 0.98 | 12.02 | 1.15 | 0.15 | 1.35 | 0.0793 | 0.184 |
| Dolomite #1 | 24.21 | 0.98 | 12.60 | 1.15 | 0.01 | 1.35 | 0.0748 | 0.168 |
| *Average* | *23.47* | *0.58* | *12.69* | *0.47* | *0.49* | *0.36* | | |

**Notes.** Errors are $2\sigma$. #Fe and #(Fe+Mn) are defined as molar ratios of Fe/(Fe+Mg) and (Fe+Mn)/(Fe+Mn+Mg), respectively.

# Appendix B

## Description of MAGHNUM Numerical Model

The computational model MAGHNUM combines modeling features described in Travis and Schubert (2005), Palguta et al. (2010), Barnhart et al (2010), Travis et al. (2012), Travis et al (2013), Travis and Schubert (2015), Bland and Travis (2017) and Travis et al (2018). It solves time-dependent equations for mass conservation, momentum conservation, energy conservation, and solute conservation, with equation of state allowing for phase changes (water/ice/vapor, and mineral changes), in 1-, 2-, or 3-D, Cartesian, cylindrical or spherical geometries. It has options for porous media flow, or a mud continuum with particulates having an additional radial flow component controlled by Stokes law. The particulates option is meant to approximate an initially unconsolidated mixture of ice crystals and a distribution of rock particle sizes. Smallest particles, less than 1 μm, are assumed to remain suspended in the fluid phase indefinitely. Larger particles may settle out eventually to form a porous bed core, but rates of settling can be greatly influenced by fluid convective currents. Water-rock ratios (W/R) can vary from computational node to another as the flow evolves. Heat sources can include decay of a number of radionuclides (up to 10), and serpentinization reactions. Thermal and/or chemical buoyancy can drive flow. Gravity is a function of radius and is recomputed every timestep as the density field evolves. Boundary conditions include open, specified, radiation, or impervious. Phase changes and chemical reactions frequently result in volume changes. A version of the MAGHNUM code has been coupled to the USGS PHREEQC chemical speciation model. Equations of the model, in spherical coordinates, are summarized below. Symbols in equations are tabulated in Table 4.

## Mass conservation

Mass conservation in a volume depends on advection:

$$\partial(\rho_b)/\partial t + \nabla \cdot (\rho_m \mathbf{u_m}) = 0 \qquad (1)$$

## Momentum conservation

Darcy flow in a permeable bed:

$$\mathbf{u_m} = -k/\mu_m (\nabla P + \rho_m \mathbf{\hat{g}}) \qquad (2)$$

where $\mathbf{u_m}$ is mud velocity and $k$ is permeability.

Substitution of equation (2) into equation (1) yields a pressure equation:

$$\partial(\rho_b)/\partial t - \nabla \cdot (\rho_m k/\mu_m \nabla P) = Ra\, \partial \rho_m/\partial r \qquad (3)$$

## Permeability

Coarse particles (diameters > 1 μm) fall from the melting regions and settle towards the center. Until the packing of coarse particles reaches a threshold at a computational mesh grid node, coarse particle trajectories may be influenced by mud convective currents. Once maximum packing is reached at a grid point, the coarse particles become immobile and form part of the core bed. The remaining mud, consisting of water plus fines, can flow through the core bed. The permeability of each grid cell in the porous, permeable core bed depends on porosity and the size distribution of particles in each grid cell. The effective permeability $k_{eff} = \Pi\, k_i^{\upsilon_i}$ where $k_i$ is the permeability of a layer having just the particle size i, and $\upsilon_i$ is the volume fraction of coarse particles occupied by particle size i, and the product is taken over the particle sizes present in each grid cell of the core. There are a number of relationships between porosity and particle size and permeability; here permeability ki is taken from the data of Berg (1970). Different soil types – sandy, silty, clayey – are reflected in the particle size distributions for each type.

## Momentum conservation in the mud mantle

Navier-Stokes equations for momentum conservation:

$$\partial \mathbf{u_m}/\partial t + (\mathbf{u_m} \cdot \nabla)\, \mathbf{u_m} = -\nabla p + \rho_m\, \mathbf{\hat{g}} + \mu_m \nabla^2 \mathbf{u_m} \qquad (4)$$

Differentiation of (4) yields a pressure equation (Harlow and Amsden, 1971):

$$\nabla^2 P = Ra\, g\, \partial \rho_m/\partial r + S_p(u_i) \qquad (5)$$

Velocity components are computed from equations 4 and/or 2, as appropriate. For these simulations, the terms on the left side of eqn. (4) are very small and are dropped.

## Bulk density

$$\rho_b = \varepsilon\, [(X_{wm}(\rho_w s_w + \rho_{ice} s_{ice} + \rho_v s_v) + (1 - X_{wm})((1 - R_{x.init} + R_x)\, \rho_{oliv} + (R_{x.init} - R_x)\, (1 + q)\, \rho_{serp})] + (1 - \varepsilon)\, \rho_{rock} \qquad (6)$$

where $R_x$ is the fraction of olivine remaining, that is, the fraction of olivine that has not yet converted to serpentine. Non-olivine minerals are included in $\rho_{rock}$. The expression in brackets multiplying $\varepsilon$ is $\rho_m$.

## Energy transport

Energy transport includes advection of enthalpy plus diffusion plus latent heat conversion plus heat of reaction from serpentinization and radiogenic heating, and is captured in the energy conservation equation.

$$\partial E/\partial t + \nabla \cdot (h_m(T)\, \rho_m \mathbf{u_m}) = \nabla \cdot (K_T(T, Ra)\, \nabla T) + \varepsilon\, X_{wm}\, \rho_{ice}\, L\, ds_{ice}/dt + \varepsilon\, (1 - X_{wm})$$

$$d\rho_{oliv}/dt \, L_{os} + \Sigma S_{rad} \, e^{-\lambda t} \qquad (7)$$

where total energy density is

$$E = (1 - \varepsilon) \, c_{rock} \, \rho_{rock} \, T + \varepsilon \, [X_{wm} \, (s_{ice} \, c_{ice} \, \rho_{ice} \, T + s_w \, e_w(T) \, \rho_w(T, C) + s_v \, \rho_v \, h_v(T)) + (1 - X_{wm}) \, ((1 - R_{x.init} + R_x) \, c_{oliv} \, \rho_{oliv} + (R_{x.init} - R_x) \, (1 + q) \, c_{serp} \, \rho_{serp})T] \qquad (8)$$

## Thermal Conductivity

At each grid node, effective $K_T$ is a volume weighting of the thermal conductivities of water, ice, vapor, and grains. If a mud ocean mantle is present, thermal conductivity is that of mud times the Nusselt number, as a means of capturing sub-grid scale mixing. In the frozen crustal layer, $K_{T \, ice}$ is modified by the Mitri & Showman (2005) formulation of Rayleigh number (Ra) dependence as a parameterization of solid state convection. Thermal conductivity of ice $K_{T \, ice}$, water $K_{T \, water}$, $K_{T \, vapor}$, and specific heat of ice are temperature dependent and given by (Grimm and McSween 1989)

$$K_{T \, ice} = 0.465 + 488.0/T \text{ W/m/K} \qquad (9)$$

$$K_{T \, water} = -0.581 + 0.00634T - 7.93 \times 10^{-6} \, T^2 \text{ W/m/K} \qquad (10)$$

$$K_{T \, vapor} = -0.0143 + 1.02 \times 10^{-4} \, T - 7.93 \times 10^{-6} \, T^2 \text{ W/m/K} \qquad (10b)$$

$$c_{p \, ice} = 7.67 \, T \text{ J/kg/K} \qquad (11)$$

Thermal conductivity and specific heat of rock are assumed to be constant. Thermodynamic properties of water and vapor (density, internal energy, enthalpy, viscosity, specific heat) are functions of temperature and pressure and are interpolated from tables generated by the SUPCRT92 model of Johnson et al. (1992).

## Solute transport

$$\partial [\varepsilon \, X_{wm} \, s_w \, C]/\partial t + \nabla \cdot (X_{wm} \, C \, \mathbf{u_m}) = \nabla \cdot (\varepsilon \, X_{wm} \, s_w \, D_c(Ra) \, \nabla C) \qquad (12)$$

In convecting regions, $D_c$ is enhanced by the same Ra number factor as for the thermal diffusivity to reflect sub-grid-scale mixing.

## Serpentinization

Here we can use the Mg end member or the Fe end member of olivine, or a mixture:

(forsterite) $2Mg_2SiO_4 + 3H_2O \rightarrow$ (serpentine) $Mg_3Si_2O_5(OH)_4$ + (brucite) $Mg(OH)_2$ (13a)

The Fe end member can also be specified:

(fayalite) $3Fe_2SiO_4 + 2H_2O \rightarrow$ (magnetite) $2Fe_3O_4 + 3SiO_2 + 2H_2$ (13b)

For the forsterite reaction, e.g., there is a significant net volume change. The density of forsterite ~ 3300 $kg/m^3$ and density of serpentine ~ 2500 $kg/m^3$. Water consumption is tracked and it is part of the volume change as well. Reaction rate depends on temperature:

$$R_x = 2^{[(T - T0)/Tscl]} R_{x0} \qquad (14)$$

where $T_0$ is a reference temperature, $T_{scl}$ is a scale factor, and $R_{x0}$ is reaction rate at $T_0$. Reaction ends in a cell when either water is entirely consumed or olivine is consumed.

$$d\rho_{oliv}/dt = -R_x \rho_{oliv} \qquad (15)$$

## Boundary conditions

At the surface, for open or specified conditions, require $P = P_{srf}$, $T = T_{srf}$, $\partial C/\partial r = 0$, $u_{3m} = 0$.

At the surface, for closed condition, normal derivatives and normal velocity component are 0. A radiation condition on temperature is also available for the open surface condition.

At the mantle-core and mantle-crust interfaces, require continuity of P, T, C; $\mathbf{u_m}$.

At the center/inner boundary, require $u_{3m} = 0$, $\partial P/\partial r = 0$, $\partial T/\partial r = 0$, $\partial C/\partial r = 0$.

## Numerical algorithm

The numerical procedure consists, at each time step, of solving for pressure using an implicit numerical discretization, then determining velocities, followed by updating mass, energy, and solute transport, then using the equation of state to reconcile ice, water, vapor and salt (if any) and temperature variables. Although the model has an option to track vapor movement, explicitly modeling two-phase liquid and vapor transport would considerably increase model complexity, and temperature conditions did not warrant that in our simulations of the convecting Ryugu parent planetesimal. If the temperature changes sufficiently at a grid node, phase changes can lead to opening up of void space, with formation of water vapor. Considerable energy is involved in vapor formation and condensation, even if transport is ignored. Phase change for the ice-water system occurs over a small temperature range around the melt temperature. A Newton-Raphson (N-R) iteration is used to solve updated mass and energy for temperature and volume fractions. If salt is present, the melt temperature can lower; in that case, a second iteration within the N-R iteration is used to reconcile all thermodynamic parameters. Time step size is computed after each time step and is controlled by the Courant restriction. The numerical discretization uses a finite volume conservative form.

## Particle transport

The model can track a distribution of coarse particle sizes having different settling velocities. Particles are divided into coarse (diameter > 1 μm), and fine (diameter < 1 μm) classes. The Stokes settling velocity for each particle size is added to the fluid velocity to determine each particle’s total velocity. Coarser particles tend to sink and form a core, as seen in previous studies (e.g., Bland & Travis 2017). Fine particles are assumed to remain suspended indefinitely. Water plus fines constitute a mud. In the model for the Ryugu parent planetesimal, based on examination of the Ryugu samples, we assume that virtually all rock grains are fine, and consequently, no rocky core forms. Simulations not reported here that do not make that assumption show that for small bodies such as the potential parent planetesimal in this study, even particles up to a few 10’s of μm remain mostly suspended for a few Myrs, as long as convective flow is active. For example, assuming a CI chondrite-type particulates model for our Ryugu parent planetesimal, that is, having a fines/coarse partitioning of 70/30 split (70% fines, 30% coarse) instead of all fines, particles up to about 25 μm in size remain suspended until convection is almost spent. A small core does form, but its volume is barely 1% of the total volume. The core is warmer than the middle interior, and the middle interior region is a little cooler than for the all-fines assumption, but the differences between the two assumptions are not large in the present case.

## Particle settling rates

Stokes settling relationship governs particles

$$V_s = ((\rho_p - \rho_f)\, g/18\mu)\, d^2 \tag{16}$$

where $V_s$ = settling velocity (cm/s), $d$ = particle diameter (mm), $\rho_p$ = particle density and $\rho_f$ = fluid density. In our model, particle velocity vector = $\mathbf{V_p} = \mathbf{V_s} + \mathbf{u_m}$, where $u_m$ is mud velocity vector. At larger sizes (> 0.25 mm), particle settling velocity deviates from the Stokes settling relationship. Rubey’s curve provides accuracy in those cases (Rubey 1933; Watson 1969).

## Porosity

Porosity of grid cells containing particles has a lower limit, specified in the input file. Minimum porosity is also a function of pressure. Porosity $\varepsilon$ relates to confining pressure $P$ through the relationship

$$\varepsilon_{min} = \varepsilon_{min0} / (1 + 0.5\,(1 - \exp(-P/p_{scl}))) \tag{17}$$

where $\varepsilon_{min0}$ and $p_{scl}$ are user supplied. This relation roughly approximates data on changes in porosity seen in sandstones (Ramm & Bjørlykke 1994).

## Viscosity

Viscosity $\mu_m$ of the mud in our model follows a power law formula

$$\mu_m = \mu_w\,(1 - c/c_{lim})^{-2.5} \tag{18}$$

where $\mu_w$ is water viscosity (a function of temperature and pressure), $c$ is volume fraction of particles and $c_{lim}$ is the volume fraction at which the mixture locks up ($c_{lim} = 0.75$), following Roscoe (1952). Zoporowski and Miller (2009)’s viscosities used for mud volcano flows lie in the range of what our model uses. Data from the oil and gas exploration literature bracket Roscoe’s curve. Fritz and Moore (1988) and Grim (1962) presented data on sand and clayey particle types. They found roughly one to two orders of magnitude difference between curves for the same concentration. Interestingly, the Roscoe curve, based on glass spheres, lies roughly mid-way between the sand and clay curves, about an order of magnitude removed from each. We use it as a compromise between pure sand muds and pure clay/silt muds. In our simulations, the highest initial value of c is 0.625. Flow rates and shear rates are very low, and shearing effects are therefore neglected. Viscosity can be affected by other factors not included explicitly in our viscosity model, such as shape of particles. Once coarse particles reach the core region and the packing density is reached, the core bed structure becomes immobile and its viscosity is effectively infinite. However, the remaining mud phase (water plus fines) can flow through the core bed’s pores, given sufficient driving force. In larger bodies, settling rates are faster but convective flow is also stronger, so the picture remains qualitatively the same. The locked-up coarse particles form a porous, permeable bed that grows in depth until the melt front has reached its limit near the surface. The mud in the pores of the core bed then consists of water plus the fine particles. This mud can still flow through the pores of the core bed if there is sufficient driving force. The driving force is provided by the energy released during serpentinization and from radiogenic heating, primarily from $^{26}Al$ and $^{60}Fe$ in the short term.

**Table 4**
Symbols in equations

| | |
|---|---|
| $\alpha$ | thermal expansivity of the fluid at a reference temperature, dimensionless |
| b | subscript referring to bulk, i.e., total density |
| C | mass fraction concentration of solute in fluid, kg-solute/kg-fluid |
| $c_{ice}$ | specific heat of ice, J/kg/K |
| $c_{rock}$ | specific heat of mineral phase, J/kg/K |
| $D_c$ | effective diffusivity, $m/s^2$ |
| E | internal energy, J/kg |
| $\varepsilon$ | porosity, fraction of volume occupied by mud, unitless |
| $\mathbf{\hat{g}}$ | gravity vector, $m/s^2$ |
| h | enthalpy, J/kg |
| H | depth of system, m |
| ice | subscript referring to ice phase volume fraction |
| k | permeability, $m^2$ |
| $K_T$ | thermal conductivity, W/m/°C |
| $\kappa$ | thermal diffusivity, $m^2/s$ |
| L | latent heat of melt, ice, J/kg |
| $L_{os}$ | heat of reaction, olivine to serpentine, J/kg |
| $\lambda$ | ln(2)/radionuclide half-life, $s^{-1}$ |
| m | subscript referring to mud |
| oliv | subscript referring to olivine |
| $\mu$ | viscosity, kg/m/s |
| P | pressure, $J/m^3$ |
| q | factor accounting for volume change during serpentinization reaction |
| r | radial position, m |
| $\rho$ | density, $kg/m^3$ |
| Ra | Rayleigh number, dimensionless, classical definition = $\rho\ \alpha\ g\ \Delta T\ H^3/\mu\ \kappa$ |
| $R_x$ | fraction of olivine remaining ( = $R_{x.init}$ initially) |
| s | volume fraction |
| srf | subscript referring to surface |
| $S_{rad}$ | energy of decay for a radionuclide, J/kg |
| t | time, seconds |
| T | temperature, °C or K, as appropriate in different equations |
| **u** | velocity vector, m/s |
| $u_i$ | velocity components, m/s; i = 1 for azimuthal, 2 for latitudinal, 3 for radial. |
| $X_{mw}$ | volume water fraction in mud |
| v | subscript referring to vapor |
| w | subscript referring to water phase |

# Appendix C

## Simulation of planetesimals with a different size or W/R ratio

### The case for a planetesimal with a lower W/R ratio of ~0.275

In this case, the W/R ratio by mass at 0.275 is much lower than for the main text case; all other variable values are the same. Figure 12 compares temperature history at two points, one near the parent body center, and one at mid-radius, on the equator, for three conditions: (i) radiogenic heating and serpentinization, but no flow (top two traces in Figure 12), (ii) radiogenic heating, but no serpentinization, and no flow (middle two traces), and (iii) radiogenic heating, serpentinization and flow, all active (bottom two traces). Figure 13 shows latitudinally averaged temperature vs. radius at two times (condition iii), 2.6 Myr and 3.0 Myr after CAIs. The interior is almost uniform in temperature at 2.6 Myr after CAIs, because hydrothermal mud convection has barely started. At 3.0 Myr after CAIs, convection is under way, and downwellings have carried colder near-surface material down to the core, cooling it temporarily. Figure 14 exhibits color-coded snapshot of temperature distribution in the planetesimal. Figure 15 typifies the magnitude of the variations in temperature between warm upwellings and cooler downwellings. The temperature vs. latitude at mid-range radius at 2.6 Myr shows little variation in the interior (Figure 15a), reflecting the fact that convection has barely started at this time. However, by just 2.8 Myr and even more so at 3 Myr, mud convection is strong; the latitudinal variations in temperature at the mid-range radius are in the 10s of degrees C (Figures 15b and 15c). The period between 2.6 Myr and 4 Myr is characterized by several episodes of significant convective mud flow. Although interior temperature is slowly decreasing, mud convection continues (see for example, Figure 14b). By 4 Myr, flow is slowly weakening as interior temperature drops, but convective motion continues for several Myr.

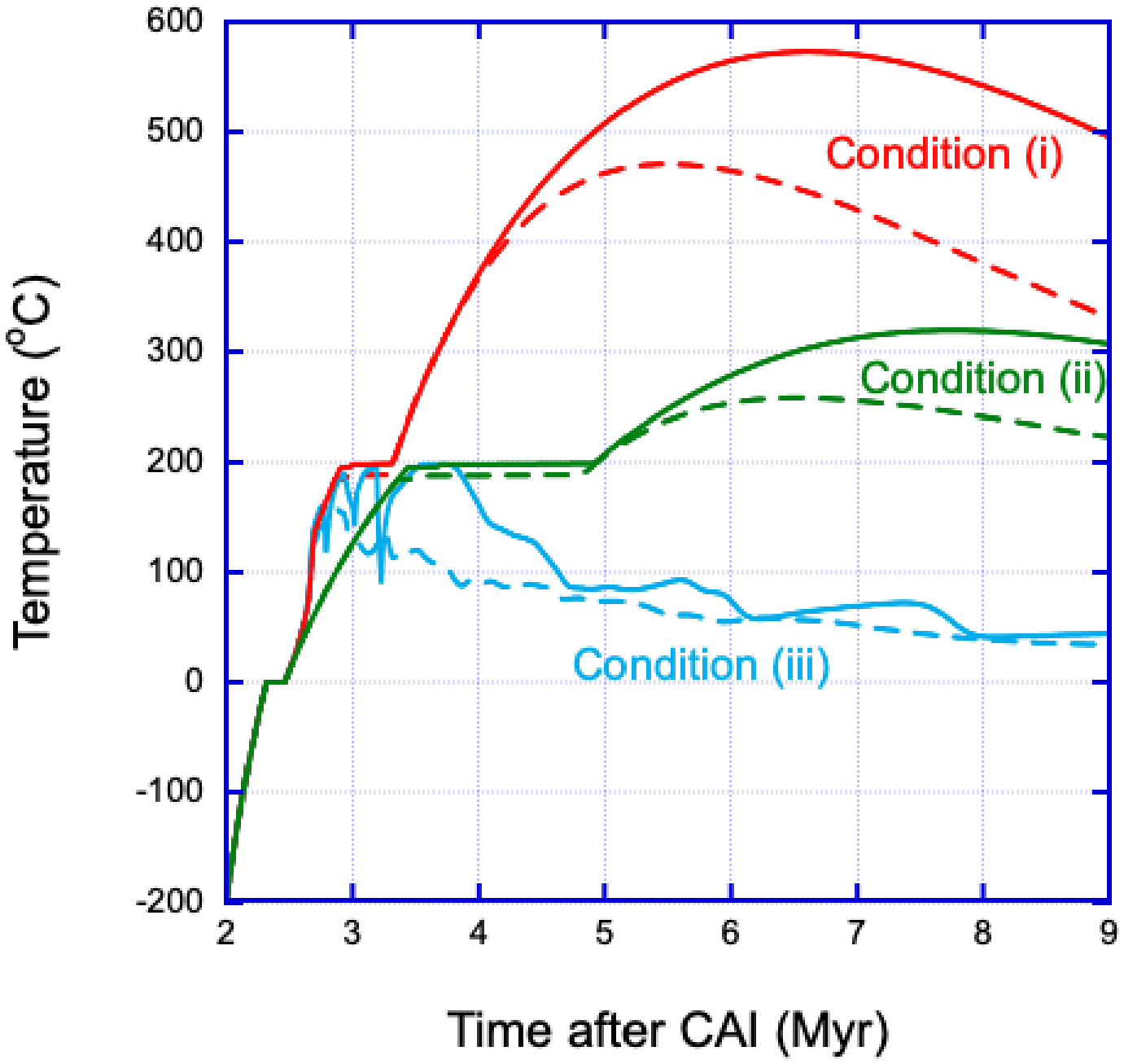

**Figure 12.** Temperature vs. time at two points in the model, one at radius = 2 km (solid lines), the other at radius = 25 km (dashed lines), both on the equator at latitude 0 degrees.

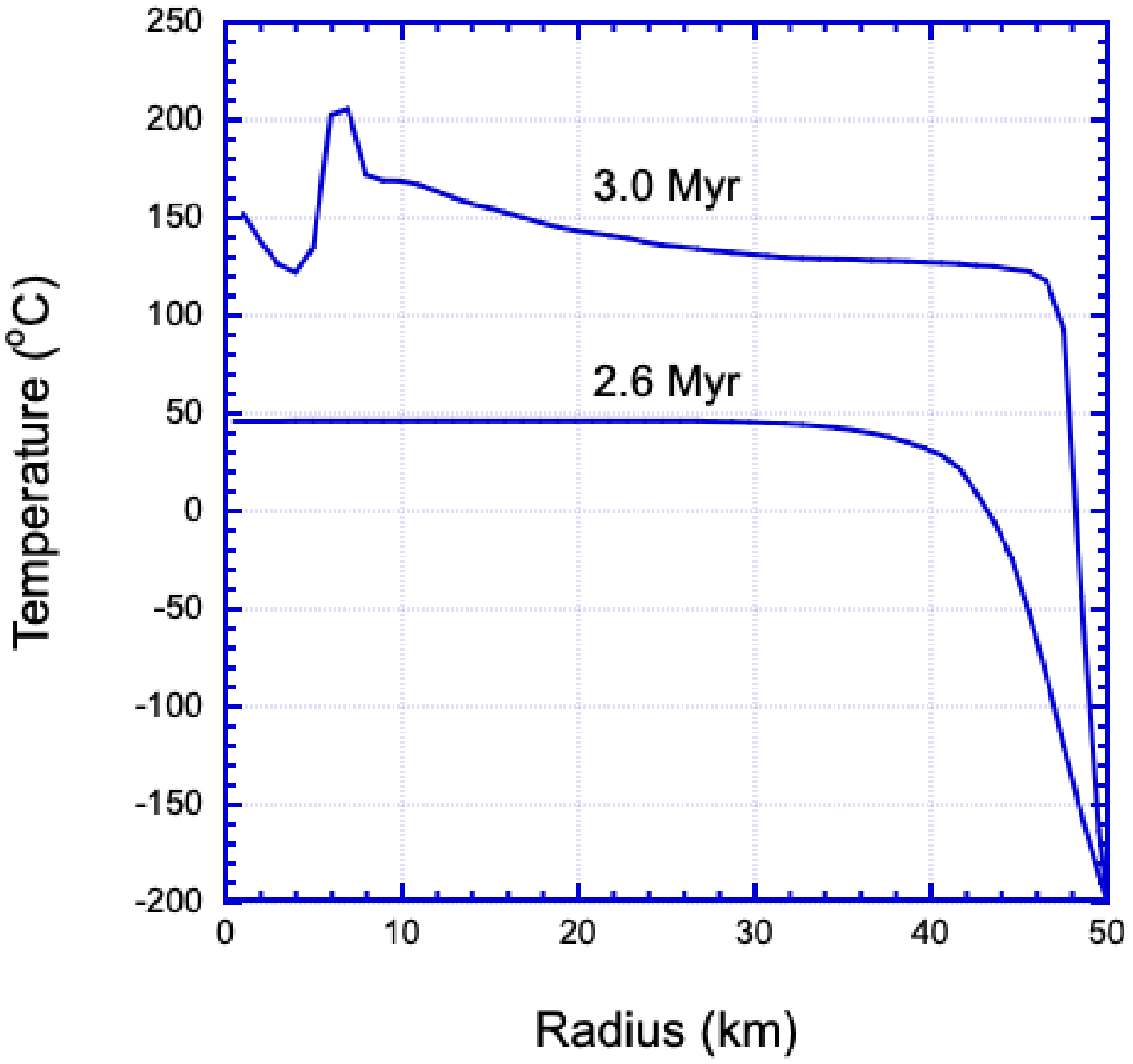

**Figure 13.** Latitudinally averaged temperature vs. radius at two times (condition iii), 2.6 Myr and 3.0 Myr after CAIs.

(a) (b)

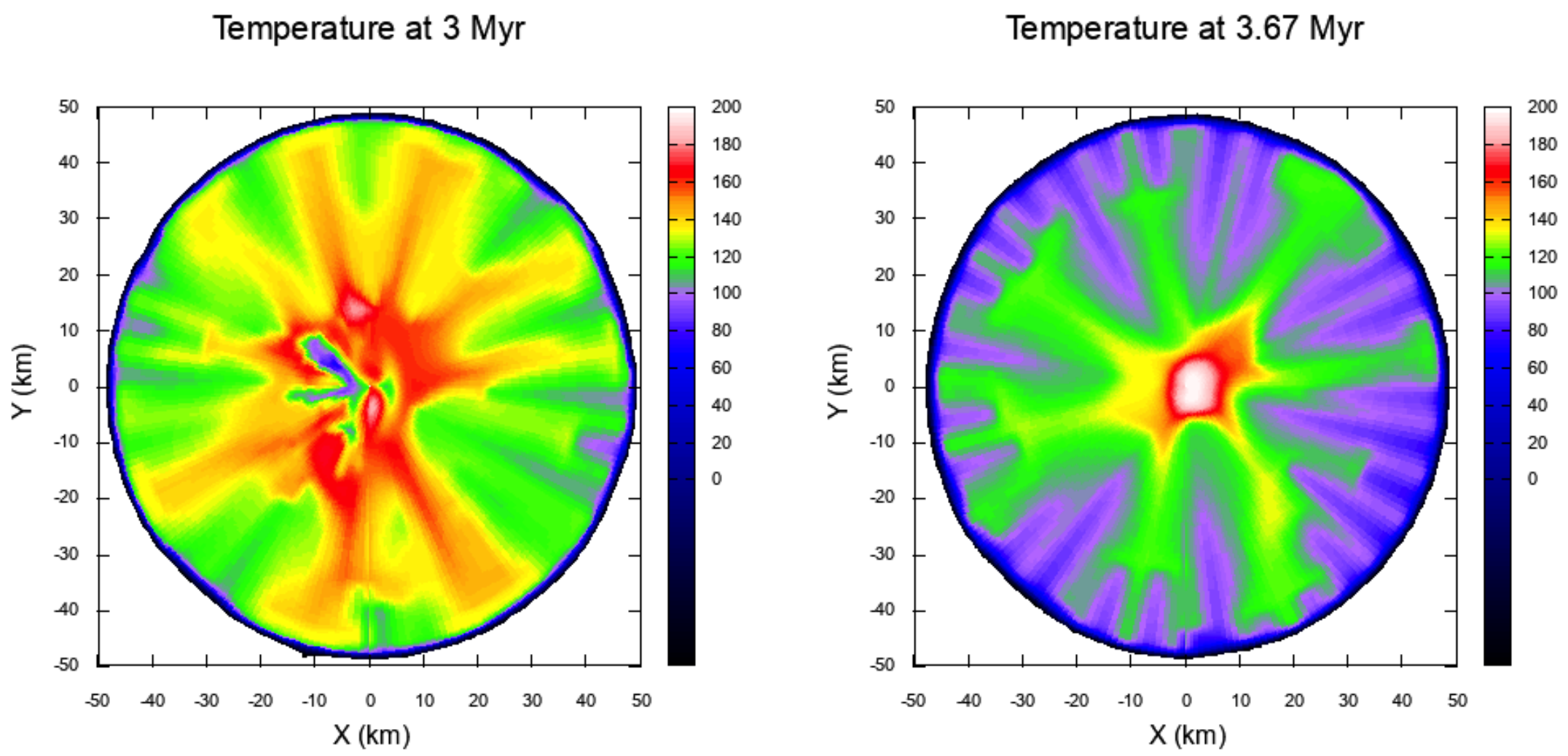

**Figure 14.** Color-coded snapshot of temperature distribution in the planetesimal. (a) At 3.0 Myr after CAIs. (b) At 3.67 Myr after CAIs, corresponding to a peak in kinetic energy, i.e., strongest convection.

(a)

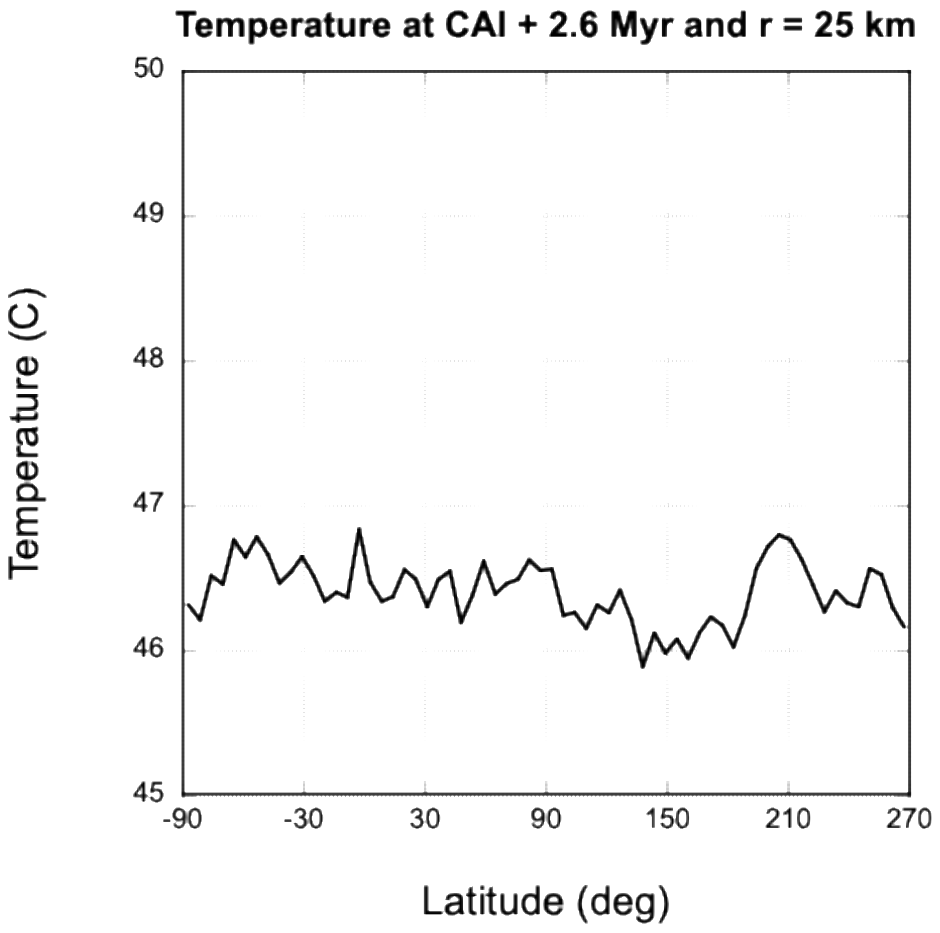

(b)

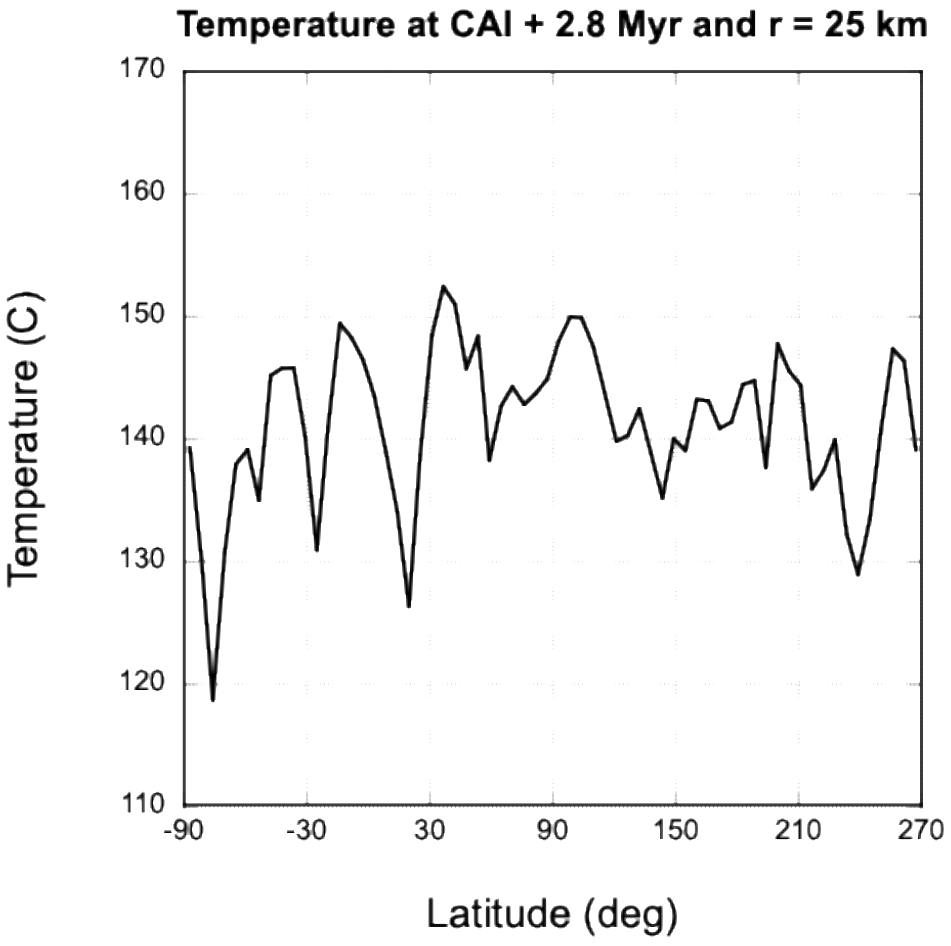

(c)

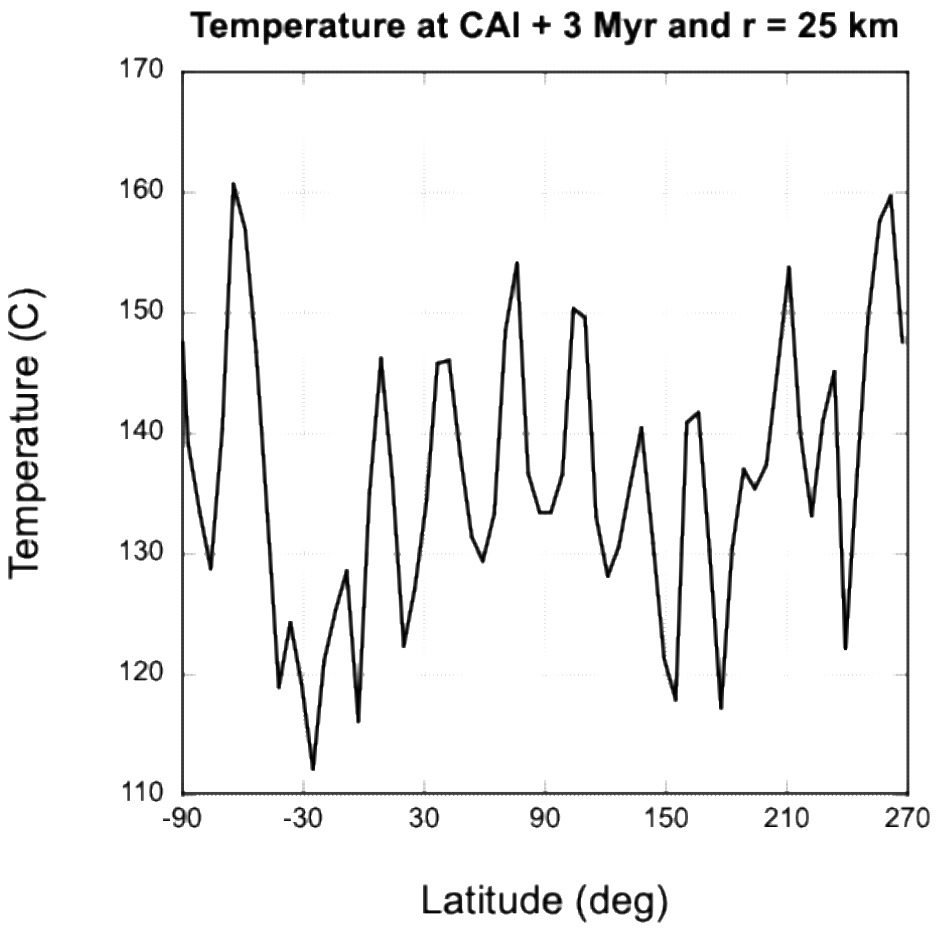

**Figure 15.** Variation of temperature at three times along a latitudinal line at mid-range radius of 25 km. (a) At 2.6 Myr, (b) at 2.8 Myr, (c) at 3.0 Myr after CAIs. South pole is at −90° (and 270°), north pole at 90°.

## The case for a larger planetesimal of 100 km in radius

In this second simulation, only the size of the parent planetesimal has changed (but W/R = 0.6, as in the case of the main text), from 50 km to 100 km radius. Figure 16 shows temperature history at the mid-radius value of 50 km. The initial stages of the temperature profile are the same as for the smaller planetesimal – a linear rise in temperature from initial condition to the freezing point. Peak temperature stays at the 100 °C level for a few 100k years, before slowly decreasing more or less linearly to about 50 °C at 4.75 Myr after CAIs. Figure 17 displays (a) latitudinally averaged temperature vs. radius and (b) kinetic energy. The interior at various times is on average almost uniform. Kinetic energy rises steeply after thawing is complete in the interior, reflecting the development of convection, peaking at about 3.5-3.6 Myr after CAIs. Then a rapid decrease follows. Internal flow persists out to about 7 Myr after CAIs. Several small oscillations occur between 3.5 and 4.5 Myr after CAIs. These correspond to large turnovers in the pattern of convection (Figures 18b and 18c). Figure 18 exhibits color-coded snapshot of temperature distribution in the planetesimal. At 3.5 Myr after CAIs (Figure 18a), the interior is at its warmest. Convection is time-dependent, showing several (5 or 6) upwelling plumes, with a few colder, sinking blobs forming near the surface. At 3.8 Myr after CAIs (Figure 18b), the convection is re-organizing. A cold blob has separated from the surface and has almost reached the center. By 4.1 Myr after CAIs (Figure 18c), a massive re-organization is apparent. Two large downwellings are cooling the interior. Peak temperature is down to about 75 °C. At 5.1 Myr after CAIs (Figure 18d), the earlier convective pattern has re-established, with about five deep upwellings, each splitting into two or more smaller upwellings near the surface. The ice shell is thin, only 2-4 km thick. The surface is actually breached at a small section near the north pole, at about 85° latitude. The breach starts at about 4.1 Myr after CAIs (Figure 18c) and continues until at least 5.1 Myr after CAIs (Figure 18d).

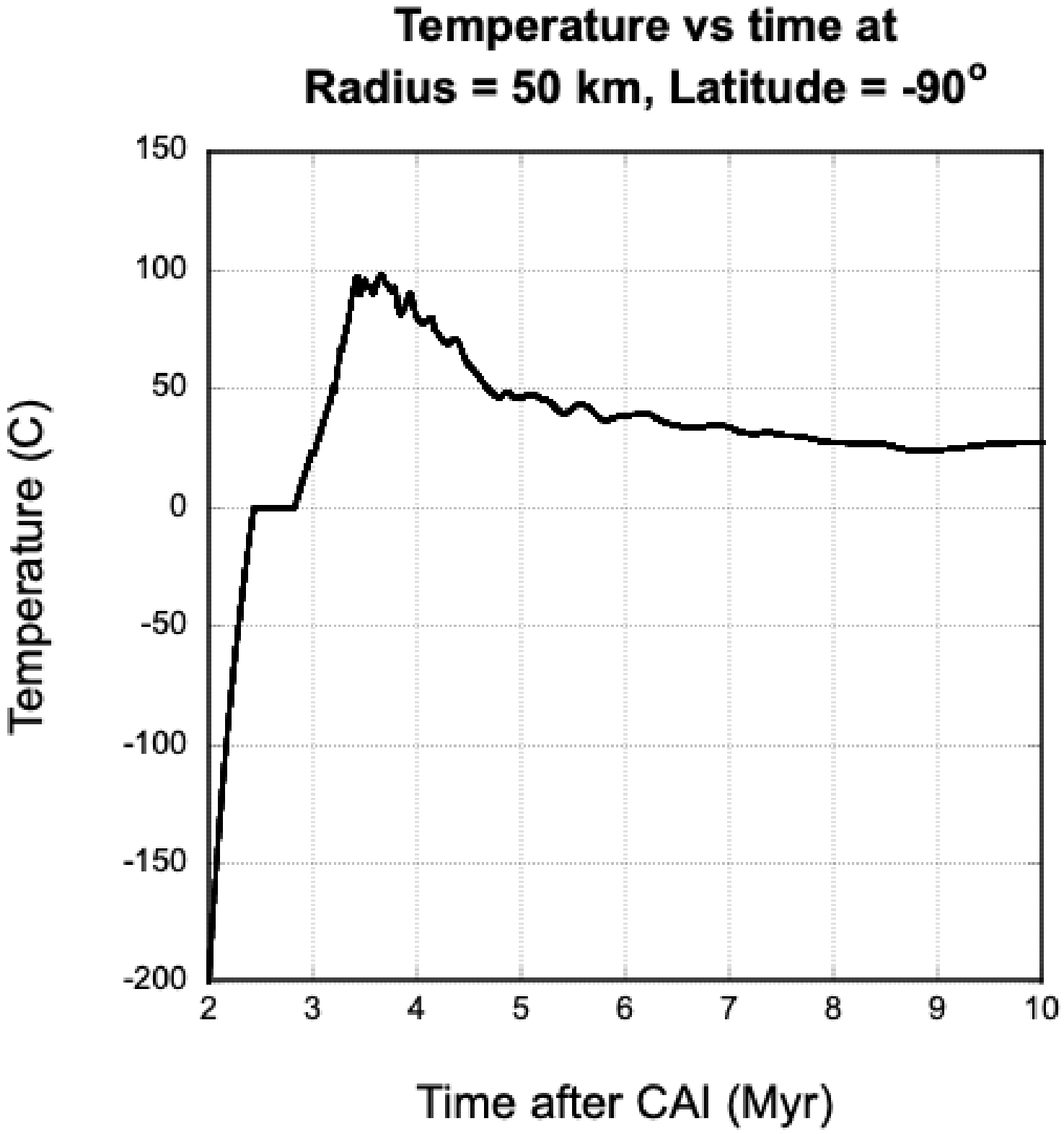

**Figure 16.** Temperature vs. time for the 100 km radius parent planetesimal at the mid-radius value of 50 km. Point taken is at latitude −90° (which corresponds to southernmost location).

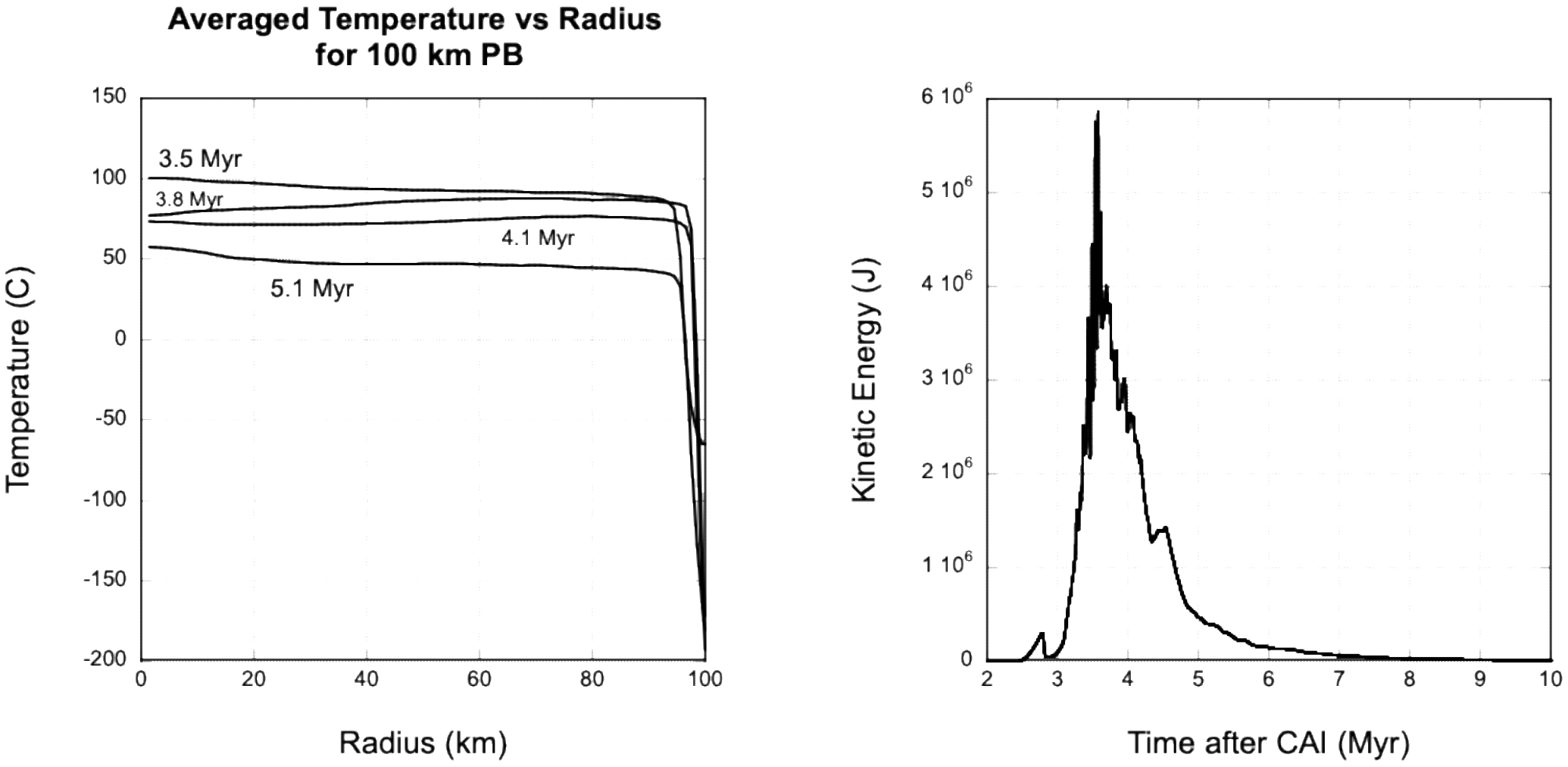

**Figure 17.** (a) Latitudinally averaged temperature vs. radius at four times (3.5 Myr, 3.8 Myr, 4.1 Myr, and 5.1 Myr after CAIs). (b) Kinetic energy (J) vs. time.

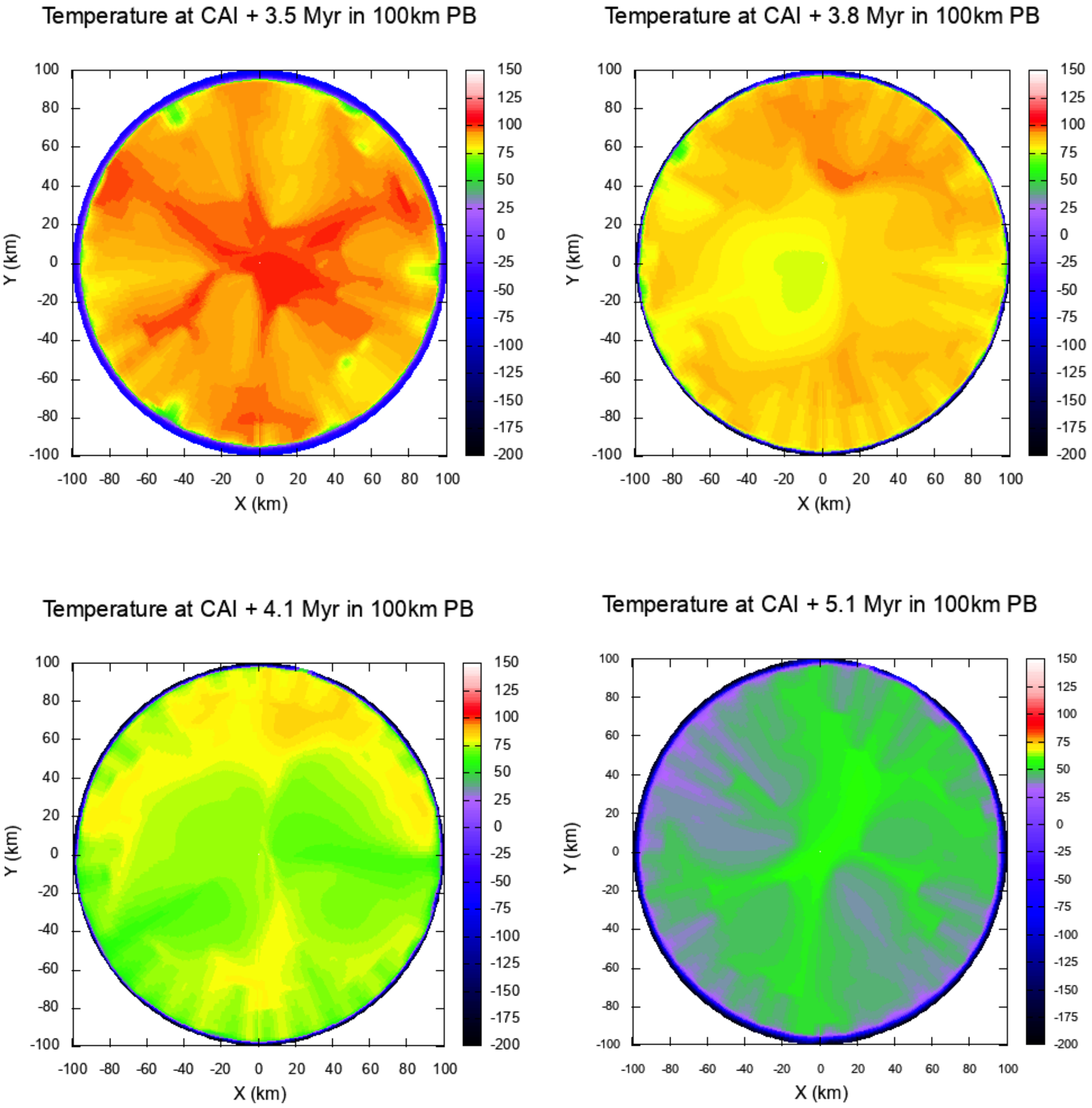

**Figure 18.** Color-coded snapshot of temperature distribution in the parent body. (a) At 3.5 Myr after CAIs. (b) At 3.8 Myr after CAIs. (c) At 4.1 Myr after CAIs. (d) At 5.1 Myr after CAIs.